\documentclass[10pt,superscriptaddress,
amsmath,aps,prc,twocolumn,nofootinbib,floatfix]{revtex4-1}
\ifdefined\DeclareUnicodeCharacter
  \DeclareUnicodeCharacter{03C9}{$\omega$}
  \DeclareUnicodeCharacter{03C3}{$\sigma$}
\fi

\usepackage{amssymb}  \usepackage{graphicx}
\usepackage{exscale}
\usepackage{textcomp}
\usepackage{enumerate}
\usepackage{enumitem}
\usepackage{amsmath}
\usepackage{empheq}
\usepackage{amssymb}
\usepackage{multirow}
\usepackage{orcidlink}
\usepackage{float}

\usepackage{color}

\usepackage[normalem]{ulem}

\newcommand{\al}{\alpha}
\newcommand{\be}{\beta}
\newcommand{\ga}{\gamma}
\newcommand{\Ga}{\Gamma}
\newcommand{\de}{\delta}
\newcommand{\De}{\Delta}
\newcommand{\ep}{\varepsilon}

\newcommand{\eps}{\epsilon}

\newcommand{\ka}{\kappa}
\newcommand{\la}{\lambda}

\newcommand{\dsp}{\displaystyle}
\newcommand{\hide}[1]{}
\newcommand{\m}{\text{m}}
\newcommand{\nm}{\text{nm}}

\newcommand{\km}{\text{km}}

\newcommand{\s}{\text{s}}

\newcommand{\MeV}{\text{MeV}}

\newcommand{\kHz}{\text{kHz}}

\newcommand{\nsat}{\ensuremath{n_{0}}}
\newcommand{\Bratio}{\lambda_n}

\newcommand{\Kfr}{\ensuremath{y_\mathrm{K}}}
\newcommand{\Kfriso}{\ensuremath{Y_\mathrm{K}^{\rm iso}}}
\newcommand{\Kfradb}{\ensuremath{Y_\mathrm{K}^{\rm adb}}}
\newcommand{\azp}{\ensuremath{\Kfr(0^+)}}
\newcommand{\nBc}{n_B^\mathrm{crit}}

\begin{document}

\title{Quark Matter Phase Boundary Propagation in Neutron Star Mergers}
 \author{M.~G.~Alford \,\orcidlink{0000-0001-9675-7005}}
 \email{alford@physics.wustl.edu}
 \affiliation{Department of Physics, Washington University in St.~Louis, St.~Louis, MO 63130, USA}
 \author{L.~Brodie\,\orcidlink{0000-0001-7708-2073}}
 \email{lbrodie@kent.edu}
  \affiliation{Center for Nuclear Research, Department of Physics, Kent State University, Kent, OH 44242, USA}
 \affiliation{Department of Physics, Washington University in St.~Louis, St.~Louis, MO 63130, USA}
 \author{A.~Haber\,\orcidlink{0000-0002-5511-9565}}
 \email{alexander.haber@tuwien.ac.at}
  \affiliation{Institute for Theoretical Physics, TU Wien, 1040 Vienna, Austria}
 \affiliation{Mathematical Sciences and STAG Research Centre,
University of Southampton, Southampton SO17 1BJ, United Kingdom}

 \author{J. Shao\,\orcidlink{0009-0004-9698-0177}}
 \email{jan.shao@wustl.edu}
 \affiliation{Department of Physics, Washington University in St.~Louis, St.~Louis, MO 63130, USA}
 \affiliation{McDonnell Center for the Space Sciences, Washington University in St.~Louis, St.~Louis, MO 63130, USA}

\date{December 22, 2026}

\begin{abstract}
We study the propagation of a phase boundary between metastable nuclear matter and quark matter under the conditions found in neutron stars, neutron star mergers, and supernovae. 
Existing studies of the observable signatures of a first-order deconfinement transition in post-merger dynamics
generally assume this conversion is instantaneous, while studies focusing on interface modes during inspiral assume the
composition is frozen. Since the transition requires a change in flavor composition, the actual rate is set by weak interactions and diffusion. To clarify the conversion timescale, and delineate its dependence on density and temperature, we analyze the pressure-driven propagation of a nuclear/quark phase boundary.
We apply the steady-state hydrodynamic equations in the isothermal and adiabatic limits and solve the equations numerically. We also derive analytic expressions that approximate the numerical results well. We find that in typical merger and supernova conditions, the phase boundary moves at a maximum speed of roughly $10^2-10^3$ m/s, which disfavors the instantaneous treatment: the conversion is slow compared with characteristic hydrodynamic timescales, but may proceed over the lifetime of a long-lived remnant. We also find that in the inspiral phase of a neutron star merger, depending on the amplitude of the density oscillation, a frozen approximation might be suitable for the calculation of interface modes.
Our results motivate the explicit inclusion of finite phase conversion rates in simulations that feature a first-order transition to quark matter.
\end{abstract}

\maketitle

\section{Introduction}

At sufficiently high densities, nuclear matter is theorized to undergo a phase transition to deconfined quark matter. While the exact nature of the phase transition is unknown, one frequently invoked scenario is a first-order phase transition with a high surface tension, leading to a sharp interface between nuclear matter and quark matter. 
Such a transition might occur 
in several astrophysical scenarios, ranging from core-collapse supernovae to mature neutron stars 
and binary neutron star mergers. There has been a significant effort to develop signatures of a first-order phase transition that might be imprinted in the gravitational or electromagnetic waves emitted, so that we can extract from observations information about the phase structure of dense matter.

Various signatures have been proposed. For example, during inspiral, a phase boundary between nuclear and quark matter may support interface modes whose excitation produces signatures that are potentially within reach of next-generation detectors like Cosmic Explorer or the Einstein Telescope \cite{Counsell:2025hcv,Pereira:2025xsi}. 

In the post-merger phase, there are also possible signatures of
a nuclear-quark phase boundary.
Several recent works have addressed this question using model equations of state that include a nuclear/quark transition \cite{Most:2018eaw,Bauswein:2018bma,Espino:2023llj,Weih:2019xvw,Harada:2023eyg,Bauswein:2020ggy,Haque:2022dsc,Fujimoto:2022xhv,Christian:2023hez,Fujimoto:2024ymt},
looking for features of the gravitational wave emission arising from the redistribution of mass
as regions of the denser phase grow or shrink in response to pressure gradients in the violent collision between the stars. 

The same phase transition may also power core-collapse supernovae: if the collapsing core of a massive star reaches the density where nuclear matter converts to quark matter, the resulting quark core can trigger a delayed second shock and explode stars that neutrino heating alone fails to explode \cite{Fischer:2010wp,Fischer:2017lag,Fischer:2021tvv}.

In older neutron stars, accretion or spin-down-induced compression may lead to the formation of a quark-matter core or to the growth of an existing one \cite{Glendenning:1997fy, Prasad:2022dom}. Depending on the conversion dynamics, this growth may proceed gradually or through discrete episodes involving metastable hadronic matter, potentially producing observable timing irregularities such as pulsar glitch-like events \cite{Zdunik:2006uw}.

In all of these scenarios, a key parameter is the speed at which the nuclear/quark phase boundary can move.
Specifically, when the pressure in the vicinity of
an existing phase boundary rises above the critical pressure, how fast can the quark matter region expand, converting the metastable nuclear matter to quark matter? The propagation speed of the
phase boundary has a profound impact on the physical outcome and observational signatures. However, in all of the cited studies, it has been treated in one of two extreme limits: the speed is assumed to be either zero or infinite.

The propagation of a nuclear/quark phase boundary has been analyzed before, mostly for the more extreme case of the conversion of hadronic stars into strange stars in the context of the strange matter hypothesis \cite{Olinto:1986je,Horvath:1988nb,Heiselberg:1991px,Lugones:1994xg,Leahy:2007we,Pagliara:2013tza,Alford:2014jha,Drago:2015fpa,Furusawa:2015vfn,Niebergal:2010ds,Ouyed:2022toz}.
This paper complements earlier work by studying a pressure-driven transition to quark matter (rather than the global instability assumed by the strange matter hypothesis), giving a survey of how the boundary speed varies as a function of the density and temperature of the nuclear phase under the conditions typical of neutron star mergers (inspiral and post-merger) and supernovae, and providing approximate analytic expressions for the boundary speed.
To achieve this, we adopt a simplified model, focusing on the dominant flavor equilibration channel in quark matter. We do not consider the reverse process, conversion of quark matter to nuclear matter, although this may also occur in situations where there are pressure oscillations.  We aim to set an approximate upper bound on the propagation speed of the boundary, so our approximations and simplifications are chosen to favor fast propagation.  

Our treatment assumes a deflagration-type conversion process, in which the pressure has risen high enough so that nuclear matter becomes metastable relative to chemically-equilibrated quark matter. Such quark matter has different flavor content from nuclear matter, so weak interactions and flavor diffusion are required for the phase boundary to move, as schematically illustrated in Fig.~\ref{fig:boundary_moves}. There is a more extreme possibility, only realized if the pressure becomes so high  (e.g.~in an externally induced shock front) that quark matter with the same flavor content as nuclear matter is energetically preferred. This opens up the possibility of a detonation-type conversion \cite{Drago:2015fpa,Furusawa:2015gjj} that does not require weak interactions and hence can proceed much faster. 

The paper is structured as follows. In Sec.~\ref{sec:formalism}, we present our assumptions and the hydrodynamic equations in the steady-state approximation.
Sections~\ref{sec:speed-isothermal} and \ref{sec:speed-adiabatic} describe the isothermal and adiabatic calculations of the boundary speed, respectively.
In Sec.~\ref{sec:results} we present our results, and in Sec.~\ref{sec:conclusion} we summarize our conclusions and describe directions for future work.
Our calculations use natural units, $\hbar=c=k_B=1$, and metric signature $(+---)$.

\begin{figure}
  \centering
  \includegraphics[width=0.65\columnwidth]{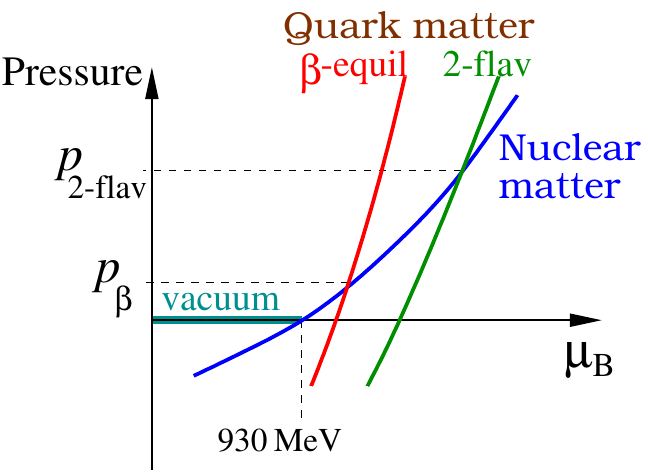}
  \caption{Pressure comparison between phases at some arbitrary temperature. 
  The ``2-flav'' line is for quark matter with exactly the same flavor content as nuclear matter (which is neutron matter in our model).
   Above pressure $P_\be$, 3-flavor chemically equilibrated quark matter is favored over nuclear matter. At $P>P_\text{2-flav}$, quark matter with the same flavor content as nuclear matter becomes favored, so weak interactions are no longer required for the conversion of nuclear to quark matter.
  } \label{fig:pressure-mu}
\end{figure}

\begin{figure}[t]
  \centering
  \includegraphics[width=\columnwidth]{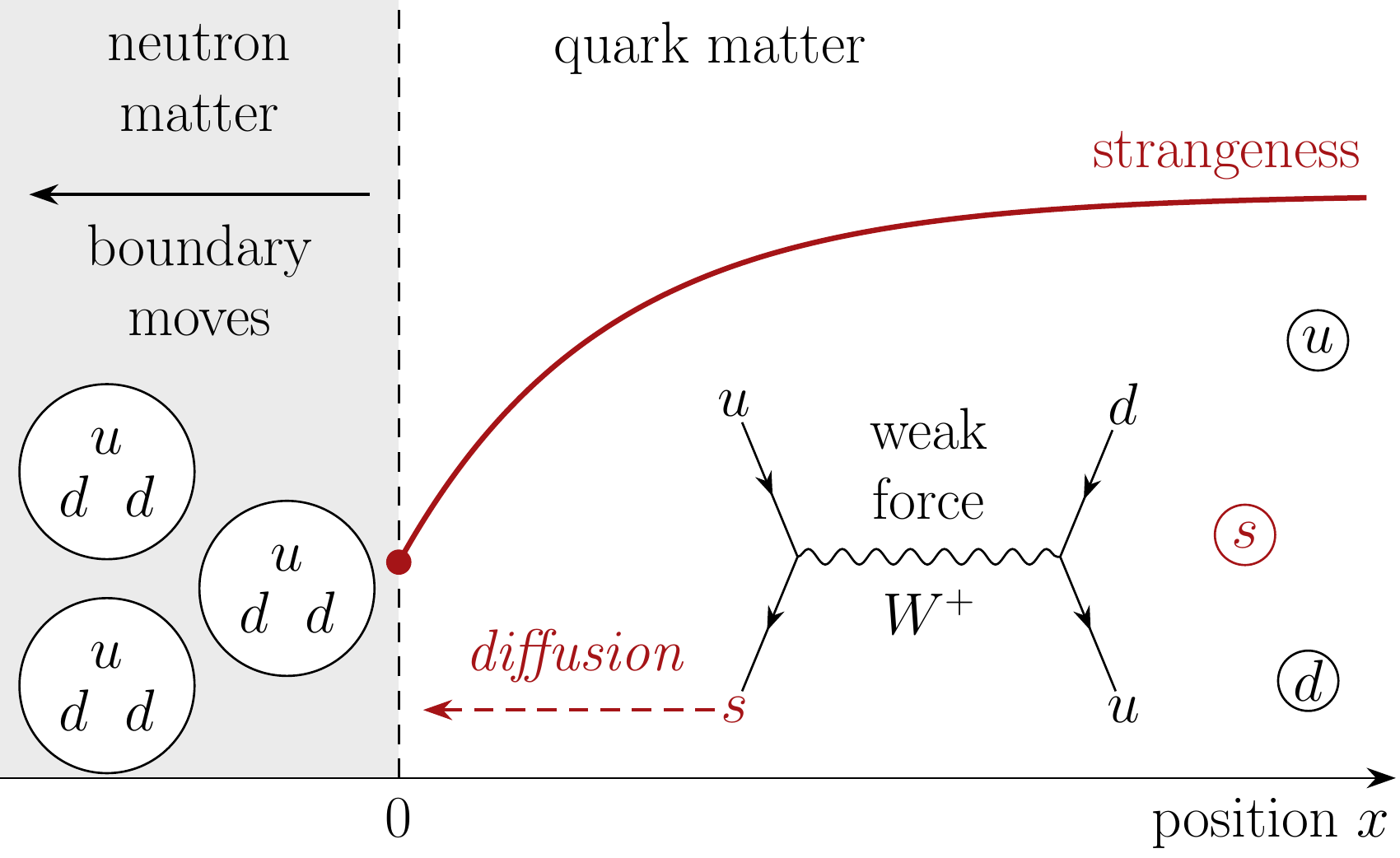}\caption{Schematic illustration in the
  neutron matter rest frame of
  how the phase boundary moves due to
  conversion of neutron matter to quark matter.
  In the ``conversion region'' behind the boundary,
  weak interactions in the quark matter create strange quarks, which diffuse upstream to the boundary and supply the minimum strangeness that is required for the freshly created quark matter to be
  thermodynamically favored over neutron matter.}
  \label{fig:boundary_moves}
\end{figure}

\section{Formalism and assumptions}
\label{sec:formalism}

\subsection{Main assumptions}\label{sec:assumptions}

We assume the phase boundary is well approximated as a flat plane, which can therefore be modeled as a one-dimensional system. This is a reasonable approximation for neutron star mergers, where the curvature of the boundary is on the kilometer scale, while its thickness is of order hundreds of nanometers (see Eq.~\eqref{eq:thickness-far}).
We defer any discussion of instabilities that would lead to a more complicated front geometry. We assume that the unknown surface tension of the phase boundary is large enough so that mixed phases are not favored. We model the nuclear phase as pure neutron matter described by the QMC-RMF3 mean-field theory~\cite{Alford:2022bpp,Alford:2023rgp,qmc_rmf3},
with the transition to quark matter occurring at
three times nuclear saturation density ($n_0=0.16\,\text{fm}^{-3}$) at $T=0$. We model quark matter as a Fermi gas of massless up, down, and strange quarks~\cite{Chodos:1974je,Farhi:1984qu}. We neglect the possibility of color superconductivity, which we expect would lead to slower flavor-changing processes because of the gapping of the quarks, and hence even slower phase boundary propagation.

In many astrophysical scenarios, the phase boundary moves in response to compression that raises the ambient pressure above the critical pressure where  3-flavor chemically-equilibrated quark matter is favored over nuclear matter (approximated as neutron matter in our case), but not reaching the pressure where 2-flavor quark matter with the same flavor content as nuclear matter would be favored. I.e., the pressure $P$ is between $P_\be$ and $P_{\text{2-flav}}$ in Fig.~\ref{fig:pressure-mu}. In our model, a chemically-equilibrated phase boundary would have to be subjected to compression by about a factor of 2 to reach $P_{\text{2-flav}}$ (see Fig.~\ref{fig:speed-isothermal}). Such extreme oscillations are not present in the inspiral phase, and seem rare in the post-merger environment as shown in Fig.~4 of Ref.~\cite{Alford:2017rxf}.  We therefore analyze the regime $P_\be<P<P_{\text{2-flav}}$ where
weak interactions are required to complete the conversion of the metastable nuclear matter to quark matter. (In the adiabatic case, the comparison is more complicated because the two phases are at different temperatures; see Sec.~\ref{sec:speed-adiabatic}). 

We will follow the standard approach to nuclear-to-quark conversion \cite{Olinto:1986je,Bombaci:2000cv,Bhattacharyya:2006vy,Niebergal:2010ds,Furusawa:2015vfn,Rosero-Gil:2020caj,Zhang:2026oke}
which exploits the clear separation between strong-interaction-driven processes such as local thermal equilibration and deconfinement, which can be treated as instantaneous on the timescales relevant to neutron star mergers, and flavor equilibration, which occurs via weak interactions and is therefore much slower and must be treated explicitly. 

We focus on the fastest flavor equilibration channel, the nonleptonic process
\begin{equation}
    d\ u \leftrightarrow u\ s\ .
\label{eq:nonleptonic}
\end{equation}
This equilibrates the quantum number that we will call ``K'', which measures the imbalance between down and strange quarks. 
We will not include electrons or neutrinos. We therefore neglect Urca processes, which are generally slower than the nonleptonic process \cite{Alford:2006gy,Sad:2007afd,Alford:2025tbp}, so including equilibration of isospin via Urca processes 
would make the boundary speed even lower.

As noted above, we assume that local thermal equilibration is fast enough so that each fluid element has a well-defined temperature $T$. 
We will first write down the hydrodynamic equations that describe the movement of the fluid, including relativistic corrections, radiative loss
and diffusion of flavor (the $K$ quantum number, defined below), and heat.
In the body of the paper, however, we will self-consistently neglect relativistic hydrodynamic corrections since we will find that the boundary moves at speeds far less than the speed of light. We will calculate the boundary propagation speed for two limiting cases: isothermal (the whole system is thermally equilibrated to the same temperature) and adiabatic (no thermal conduction). We defer treatment of heat conduction and radiation to future work.

\subsection{Formalism}

To calculate the speed at which the nuclear/quark phase boundary propagates through neutron matter, we will look for a steady-state solution to the equations that describe the propagation of a deflagration front. 

We work in the rest frame of the phase boundary, which is located at $x=0$,
as seen in the example profile shown in Fig.~\ref{fig:boundary_profile}.
At $x<0$ there is pure neutron matter which we take to be homogeneous, neglecting any disturbance propagating ahead of the phase boundary. The neutron matter flows towards the boundary with a velocity $u(x\,{=}\,0^-)$, which we aim to calculate. Neutron matter at $x=0^-$ deconfines into denser quark matter at $x=0^+$, with a nonzero strangeness fraction that makes the conversion thermodynamically favorable under the prevailing conditions. The strangeness is supplied by diffusion from the conversion region at $x>0$, where it is created by weak interactions leading to a flavor gradient that drives diffusion of strange quarks 
upstream towards the boundary. This is how the freshly created quark matter at $x=0^+$ can immediately have a larger strangeness fraction than was present in the incoming neutron matter. As $x\to\infty$, the quark matter approaches a fully chemically-equilibrated state. We choose the initial quark-matter composition such that the steady-state boundary propagation speed is maximized, as described below.

The parameters that describe the state of the matter at any given position $x$ are: 
\begin{equation}
\begin{array}{l@{\quad}l}
  n_B  & \text{baryon number density} \\
  n_{\mathrm{K}} \equiv \dfrac{n_d-n_s}{2} & \text{``K'' density} \\
  u & \text{velocity in the $x$ direction} \\[0.5ex]
  T & \text{temperature} 
\end{array}
\label{eq:properties}
\end{equation}
From these one can, via the nuclear and quark equations of state (see Appendix~\ref{sec:bag_model}), calculate other properties such as pressure $P$, baryon chemical potential $\mu_B$, energy density, and the K chemical potential 
\begin{equation}
    \mu_{\mathrm{K}}=\mu_d-\mu_s \ ,
\end{equation}
which relaxes towards zero via the nonleptonic weak interaction Eq.~\eqref{eq:nonleptonic}. Much of our analysis will be expressed in terms of the local K fraction
\begin{equation}
 \Kfr(x)\equiv\frac{n_{\mathrm{K}}(x)}{n_B(x)}\ .
 \label{eq:a_definition}
\end{equation}

\subsection{Hydrodynamic equations}
\label{sec:hydro-thermal}

Although our calculations will focus on the isothermal and adiabatic regimes, we first present the more general hydrodynamic equations including the effects of 
flavor and heat diffusion and radiative energy loss but neglecting viscous stresses. 

The stress-energy tensor without viscosity terms takes the form~\cite{Eckart:1940te,Harutyunyan:2023nvt}
\begin{equation}
T^{\mu\nu}=(P+\eps) U^\mu U^\nu-P g^{\mu\nu}\\
+U^\mu q_\mathrm{th}^\nu+q_\mathrm{th}^\mu U^\nu\,,
\label{eq:stress_tensor}
\end{equation}
and the fluid flow is defined by the baryon current
\begin{equation}
    J_B^\mu=n_B U^\mu \,,
\end{equation}
where $U^\mu = (\gamma,u_x,u_y,u_z)$ is the baryon fluid four-velocity, with Lorentz factor $\gamma=1/\sqrt{1-v^2}=\sqrt{1+u^2}$, spatial component of the four-velocity $u=\gamma v$, and lab-frame three-velocity $v$.
The heat current $q_{\text{th}}^\nu$ is purely spatial in the local fluid frame, i.e., $U_\mu q_{\text{th}}^\mu=0$.

We now apply the relevant conservation laws.
Baryon number is conserved, while radiation can carry energy and momentum out of the fluid, and there is a K-flavor current, whose conservation is violated by weak interactions:
\begin{equation}
\begin{aligned}
    \partial_\mu J_B^\mu&=0 \, ,\\
    \partial_\mu T^{\mu\nu}&=-Q^\nu \, ,\\
    \partial_\mu J_{\mathrm{K}}^{\mu}&=-\Gamma_{\mathrm{K}} \, ,
\end{aligned}
\label{eq:formal-eqs}
\end{equation}
where $Q^\nu$ is the radiation energy-momentum loss per unit spacetime volume, $\Gamma_{\mathrm{K}}$ is the rate of down-to-strange quark conversion (see Appendix~\ref{sec:K-creation}). The K current is 
\begin{equation}
    J_{\mathrm{K}}^\mu = n_{\mathrm{K}} U^\mu + D_{\mathrm{K}}^\mu\ ,
\end{equation}
\begin{equation}
D_{\mathrm{K}}^\mu
=
D_{\mathrm{K}}\Delta^{\mu\nu}\partial_\nu n_{\mathrm{K}}\ ,
\end{equation}
where $\Delta^{\mu \nu}=(g^{\mu\nu}-U^\mu U^\nu)$ projects onto directions orthogonal to the fluid four-velocity and $D_{\mathrm{K}}$ is the K-diffusion coefficient (see Appendix~\ref{sec:K-diffusion}). 

We now formulate these conservation equations in the planar
phase boundary rest frame. Derivatives with respect to $t$, $y$, and $z$ vanish. Then baryon number conservation gives
\begin{equation}
\frac{d}{dx}(n_Bu)=0\,,
\end{equation}
and energy-momentum conservation reduces to 
\begin{align}
\frac{d}{dx}\left[(P+\eps)\gamma u+\frac{\gamma^2+u^2}{\gamma} q_\mathrm{th}^x\right]&=-Q^0\,,\label{eq:energy_balance_exact}\\
\frac{d}{dx}\left[(P+\eps)u^2 + P +2u q_\mathrm{th}^x\right]&=-Q^x\,.\label{eq:momentum_balance_exact}
\end{align}
Note that we have used $q_\mu U^\mu=0$ and $\gamma^2 - u^2 = 1$.

For the heat current $q^\mu_\mathrm{th}$, we use the Eckart heat law neglecting an acceleration term under our steady flow assumption~\cite{Eckart:1940te,Lopez-Monsalvo:2010oeo} 
\begin{equation}
q_\mathrm{th}^{x}=-\kappa_\mathrm{th}\gamma^2\frac{dT}{dx} \,,
\label{eq:heat_flux_main}
\end{equation}
where $\kappa_\mathrm{th}$ is the thermal conductivity~\cite{Heiselberg:1993cr}.

In our 1-dimensional geometry
we write the spatial component of the K current as
\begin{equation}
    J_{\mathrm{K}}^x = un_{\mathrm{K}} - \gamma^2 D_{\mathrm{K}}\frac{d}{dx}n_{\mathrm{K}} \ .
\end{equation} 
In a full treatment, radiative energy loss would occur via neutrinos, but our model does not include leptons, so
we set $Q^\mu=0$ to arrive at the following set of hydrodynamic equations
\begin{subequations}\label{eq:front_system_thermal}
\begin{align}
\frac{d}{dx}(u n_B)&= 0\,, 
\label{eq:baryon_conservation_thermal}\\
\frac{d}{dx}\left[(P+\eps)\gamma u+\frac{\gamma^2+u^2}{\gamma} q_\mathrm{th}^x\right]&=0\,,
\label{eq:energy_conservation_thermal}\\
\frac{d}{dx}\left[(P+\eps)u^2 + P +2u q_\mathrm{th}^x\right]&=0\,,
\label{eq:momentum_conservation_thermal}\\
\frac{d}{dx}J_{\mathrm{K}} &= -\Gamma_{\mathrm{K}}\,.
\label{eq:K_conservation_thermal}
\end{align}
\end{subequations}
In Appendix~\ref{sec:rankine-hugoniot} we show how these
equations are related to the Rankine–Hugoniot conditions.
To achieve our goal of obtaining
 plausible estimates of the boundary propagation speed through neutron matter, $u(0^-)$, we defer a full treatment of heat
transport to future work, and focus on solving Eqs.~\ref{eq:front_system_thermal} in the isothermal and adiabatic limits.

The isothermal limit (Sec.~\ref{sec:speed-isothermal}) is obtained by assuming infinite thermal conductivity, so the system will have a uniform temperature.

The adiabatic limit (Sec.~\ref{sec:speed-adiabatic}) is obtained by setting the thermal conductivity to zero, so entropy is conserved, apart from
contributions from irreversible processes such as flavor diffusion and weak interactions that
relax the system towards chemical equilibrium.
The steady-state boundary profile will then have a spatially varying temperature.

Anticipating the results that will be presented in Sec.~\ref{sec:results}, which find that the typical boundary propagation speeds are
around a millionth of the speed of light, we will ignore relativistic effects from now on by setting $\gamma = 1$ and dropping $\mathcal{O}(u^2)$ corrections, so we no longer distinguish the three-velocity $v$ from the $x$ component $u=\gamma v$ of the four-velocity.

\section{Boundary propagation speed: isothermal case}
\label{sec:speed-isothermal}

\subsection{Isothermal hydrodynamic equations}
\label{sec:isothermal-equations}

The isothermal limit is obtained by taking
$\kappa_\mathrm{th}\to\infty$ in Eqs.~\ref{eq:front_system_thermal}.
This yields
\begin{subequations}\label{eq:front_system_isothermal}
\begin{align}
\frac{d}{dx}(u n_B)&= 0\,, 
\label{eq:baryon_conservation_isothermal}\\
\frac{d}{dx}T(x) &=0\,,
\label{eq:isothermal_condition}\\
\frac{d}{dx} P(x) &=0\,,
 \label{eq:momentum_conservation_isothermal}\\
 \frac{d}{dx}J_{\mathrm{K}} &= -\Gamma_{\mathrm{K}}\ ,
    \label{eq:K_conservation_isothermal}
\end{align}
\end{subequations}
where we obtained Eq.~\eqref{eq:isothermal_condition} from the $\kappa_\mathrm{th}\to\infty$ limit of Eq.~\eqref{eq:energy_conservation_thermal} (or 
\eqref{eq:momentum_conservation_thermal}) combined with \eqref{eq:heat_flux_main}. Eq.~\eqref{eq:momentum_conservation_isothermal} is obtained by writing Eqs.~\eqref{eq:energy_conservation_thermal} and \eqref{eq:momentum_conservation_thermal} as $(P+\eps)u + q_\text{th} = C_1$ and $P+2uq_\text{th}=C_2$ where $C_1$ and $C_2$ are independent of $x$, and eliminating $q_\text{th}$ and dropping terms of order $u^2$ to obtain $P = C_2 - 2uC_1$. Using the fact that $q_\text{th}\to 0$ as $x\to\infty$ (because all gradients, including $dT/dx$, vanish), we can see that $C_1/C_2$ is of order $u$, so again dropping terms of order $u^2$, we find that $P$ is independent of $x$. 

The first three equations give us simple constancy conditions for the baryon current, temperature, and pressure. Thus, to obtain the profile of the moving phase boundary, we only need to solve the K transport equation Eq.~\eqref{eq:K_conservation_isothermal}, a second-order differential equation that can be recast as two first-order differential equations for the K density and current,
\begin{subequations}
\label{eq:reduced_BVP}
\begin{align}
 \frac{d}{dx}n_{\mathrm{K}} &=\frac{un_{\mathrm{K}}-J_{\mathrm{K}}}{D_{\mathrm{K}}}\,,
\label{eq:BVP_nK}\\
 \frac{d}{dx}J_{\mathrm{K}} &=-\Gamma_{\mathrm{K}}\,,
\label{eq:BVP_jK}
\end{align}
\end{subequations}
where $D_{\mathrm{K}}$ and $\Ga_{\mathrm{K}}$ in quark matter ($x>0$) are given in Appendix \ref{sec:K-diffusion}. We do not need to know $D_{\mathrm{K}}$ or $\Ga_{\mathrm{K}}$  in nuclear matter ($x<0$), because we assume it is uniform ($x$-independent) and equilibrated. At the boundary itself we expect $\Ga_{\mathrm{K}}$ will remain finite, but the right side of Eq.~\eqref{eq:BVP_nK} will include a 
delta-function singularity (as the corresponding equation for $dn_B/dx$ does, since $u$ and $n_B$ both have discontinuities).

There is now a well-defined procedure for constructing a solution to the hydrodynamical equations.  
Assume we have solved Eqs.~\eqref{eq:reduced_BVP} up to some position $x$, giving $n_{\mathrm{K}}(x)$ and $J_{\mathrm{K}}(x)$.
We can combine this with the already-specified $x$-independent values of
$J_B$, $P$, and $T$ and the quark matter equation of state (Appendix~\ref{sec:bag_model}) at the prescribed temperature to solve for the remaining properties of the matter at $x$, such as $n_B(x)$, $u(x)$, $\mu_B(x)$, $\mu_{\mathrm{K}}(x)$, etc.
This allows us to calculate $D_{\mathrm{K}}(x)$ and $\Gamma_{\mathrm{K}}(x)$ (see Appendix~\ref{sec:K-creation}) and thereby obtain $n_{\mathrm{K}}(x+\de x)$ and $J_{\mathrm{K}}(x+\de x)$.

\subsection{Boundary conditions}
\label{sec:isothermal_boundary_conditions}

To construct the boundary profile, we need 5 initial conditions specifying the state of the incoming nuclear matter: $n_B(0^-)$, $n_{\mathrm{K}}(0^-)$, $dn_{\mathrm{K}}/dx(0^-)$, $T(0^-)$, $u(0^-)$.
However, since we assumed the incoming matter is  neutron matter, for which $n_{\mathrm{K}}=n_d/2$, we have
\begin{equation}
  n_{\mathrm{K}}(0^-)=n_B(0^-)\,,
  \label{eq:nK-nuclear}
\end{equation}
and since we have assumed the neutron matter is uniform,
\begin{equation}
  \dfrac{dn_{\mathrm{K}}}{dx}(0^-)=0\,,
  \label{eq:dnKdx-nuclear}
\end{equation}
so we only need to specify $n_B(0^-)$,  $T(0^-)$, $u(0^-)$, which fixes the $x$-independent parameters $J_B$ and $P$ for the whole solution.

The first step in solving Eqs.~\eqref{eq:reduced_BVP} is to relate the K density and K current at $x\,{=}\,0^+$ to the initial conditions at $x\,{=}\,0^-$, after which we can evolve the solution to $x=+\infty$ using Eqs.~\eqref{eq:reduced_BVP}.

Integrating Eq.~\eqref{eq:BVP_jK} across the sharp interface yields the continuity condition $J_{\mathrm{K}}(0^+)=J_{\mathrm{K}}(0^-)$, which can be re-expressed using Eq.~\eqref{eq:BVP_nK} as a
hydrodynamic jump condition,
\begin{equation}
 u(0^+)n_{\mathrm{K}}(0^+)
 -\left[D_{\mathrm{K}}\frac{dn_{\mathrm{K}}}{dx}\right]_{0^+} = u(0^-)n_{\mathrm{K}}(0^-)\,.
\label{eq:jump_K-}
\end{equation}
We do not need to know the K diffusion coefficient on the nuclear side because we have assumed there is no gradient there. 

We cannot integrate Eq.~\eqref{eq:BVP_nK} to obtain an analogous relation between $n_{\mathrm{K}}(0^-)$ and $n_{\mathrm{K}}(0^+)$, because the right side of Eq.~\eqref{eq:BVP_nK} includes an unknown delta-function divergence at $x=0$.
We therefore have to treat $n_{\mathrm{K}}(0^+)$ as an additional parameter of the system.
In our calculations we will choose the value of $n_{\mathrm{K}}(0^+)$ that maximizes the speed of the boundary.

Since the solution must yield equilibrated quark matter as $x\to\infty$, we also impose the boundary condition 
\begin{equation}
    \mu_{\mathrm{K}}(\infty)=0 \ ,
\end{equation}
which for our model of quark matter
(where $m_s=0$) is equivalent to $n_{\mathrm{K}}(\infty)=0$.
This turns Eqs.~\eqref{eq:reduced_BVP} into an eigenvalue problem, where for given $n_B(0^-)$, $T(0^-)$, and $n_{\mathrm{K}}(0^+)$ there is only one value of the incoming neutron matter velocity $u(0^-)$ that yields a valid solution. 

The final step is to choose a value for $n_{\mathrm{K}}(0^+)$, or equivalently (see Eq.~\ref{eq:a_definition})
$\Kfr(0^+)$, the K fraction in freshly created quark matter. This lies between 0 (corresponding to quark matter with equal numbers of $u$, $d$, and $s$ quarks) and $1$ (corresponding to quark matter with no strangeness, i.e., having the same flavor content as neutron matter, $\Kfr(0^-)=1$).  We will choose it so as to give the maximum speed of the boundary. We expect that the speed will be a monotonically increasing function of $\Kfr(0^+)$, since
neutron to quark matter conversion becomes easier (requires fewer weak interactions and less K diffusion) as the flavor content of the quark matter becomes more similar to that of nuclear matter. This expectation will be confirmed by our analytic approximation (Appendix~\ref{sec:isothermal-analytic}).
 
We will therefore set $\Kfr(0^+)$ to $\Kfriso$, the largest 
value of $\Kfr(0^+)$ provided by saturating the requirement that the quark matter at $x=0^+$ must be thermodynamically favored over the neutron matter at $x=0^-$. Since these two forms of matter are at the same pressure and temperature, the favored  phase is the one with lower Gibbs free energy per baryon $g$, which is the same as the average chemical potential,
\begin{equation}
 g = \mu_B + \dfrac{n_{\mathrm{K}}}{n_B}\mu_{\mathrm{K}} \, .
 \label{eq:Gibbs-def}
\end{equation}
The requirement is saturated when $g(0^+)=g(0^-)$.
(Note that since neutron matter is in chemical equilibrium in our model, it has $\mu_{\mathrm{K}}=0$, so $g(0^-)=\mu_B(0^-)$.)
Thus, for a given neutron matter baryon density and temperature,
$\Kfriso$ is determined by the equation of state, see Eq.~\eqref{eq:isothermal_matching}.
Quark matter with $\Kfr(0^+)>\Kfriso$ would have insufficient strangeness to make it favored over neutron matter (see Fig.~\ref{fig:pressure-mu} and Ref.~\cite{Alford:2014jha}).

We can now obtain the boundary speed in terms of the density and temperature of the neutron matter. We do this by solving Eqs.~\eqref{eq:reduced_BVP} as described in Sec.~\ref{sec:isothermal-equations} using the boundary conditions described above.

Our results presented in Sec.~\ref{sec:results} will be obtained by solving the differential equations numerically. However, as we now describe, one can also formulate an approximate analytic solution, which is helpful for interpreting the results.

\subsection{Analytic approximation}
\label{sec:isothermal-approx}

\begin{figure}
    \centering
    \includegraphics[width=\linewidth]{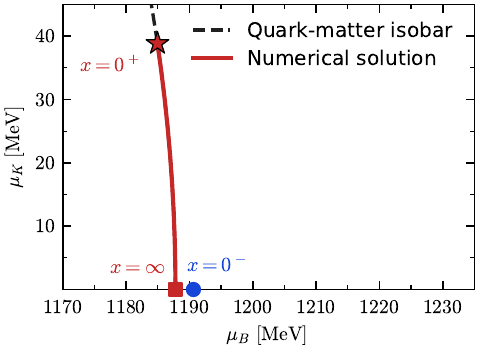}
    \caption{
    The trajectory (red line) in the $(\mu_B,\mu_{\mathrm{K}})$ plane that is followed by isothermal quark matter in the conversion region, from $x=0^+$ to $x=\infty$.
   The dashed curve is the relevant quark-matter isobar.
    This example is for $n_B(0^-)=3n_0$, $T=10\,\MeV$,
     and $\Kfr(0^+)=0.15$. 
     }
    \label{fig:isobar_muB_muK}
\end{figure}

In the conversion region, the matter follows an isobar in the $(\mu_B,\mu_{\mathrm{K}})$ plane. Since $\mu_{\mathrm{K}}$ is typically much smaller than $\mu_B$ the dominant contribution to the pressure is of order $\mu_B^4$ (Eq.~\eqref{eq:QM-EoS-2nd-order}) so
$\mu_B$ is expected to vary only slightly. This is confirmed by plotting a typical numerically calculated conversion region profile in the $(\mu_B,\mu_{\mathrm{K}})$ plane (red line in Fig.~\ref{fig:isobar_muB_muK}). This motivates an approximation where $\mu_B$ and $n_B$ (and therefore the velocity $u$, see \eqref{eq:baryon_conservation_isothermal}) are assumed independent of $x$, taking constant values $\mu_B^{(+)}$, $n_B^{(+)}$, and $u^{(+)}$ over the region $x>0$. The result,  derived in Appendix~\ref{sec:isothermal-analytic}, is an approximate expression for the maximum isothermal boundary speed,
\begin{equation}
\begin{aligned}
u^{\max}_\mathrm{iso}(0^-)&\simeq(210\, {\rm m/s})
\frac{n_B^{(+)}}{n_B(0^-)}\\
&\times\left(\frac{\mu_B^{(+)}}{1200\,\MeV}\right)^{\!17/6}
\left(\frac{10\,\MeV}{T}\right)^{\!5/6}
\biggl(\dfrac{0.4}{\al_s}\biggr)^{\!5/6}\\
&\times\Kfriso \sqrt{\dfrac{(\Kfriso)^2+162\pi^2T^2/(\mu_B^{(+)})^2}
{1-\Kfriso}}\ .
\end{aligned}
\label{eq:isothermal_speed_scaling}
\end{equation}
where $\Kfriso$ is given by solving
Eq.~\eqref{eq:isothermal_matching}.

We find (see Fig.~\ref{fig:isothermal-contour-compare}) that this approximation agrees reasonably well with the numerical solution.
This indicates that the maximum boundary speed will typically be of order $100\,\m\s^{-1}$.

\subsection{Thickness of the conversion region}
\label{sec:boundary-thickness}

We can also estimate the thickness of the conversion region, which determines the range of curvature that is compatible with our assumption of a planar geometry.
Making the same approximations as we used in our analytic estimate of the isothermal boundary propagation speed (Appendix~\ref{sec:isothermal-analytic}) we take the baryon density $n_B^{(+)}$, quark matter fluid speed $u^{(+)}$, and diffusion coefficient $D_{\mathrm{K}}$ to be independent of $x$. Eliminating $J_{\mathrm{K}}$ from the K transport equations Eqs.~\eqref{eq:reduced_BVP}, using the rate \eqref{eq:cubic_rate}, and assuming the boundary moves slowly enough that advection is negligible compared with diffusion, $u^{(+)}|d\Kfr/dx| \ll D_{\mathrm{K}}|d^2\Kfr/dx^2|$, the K current equation becomes
\begin{equation}
    \dfrac{d^2 \Kfr}{dx^2} =
    \dfrac{\ga_{\mathrm{K}}}{D_{\mathrm{K}}}\biggl(\Kfr^3 + \Bigl(\dfrac{9\pi}{\mu_B^{(+)}}\Bigr)^2 T^2\,\Kfr\biggr) .
    \label{eq:k_current_super_sub_thermal}
\end{equation}
We now distinguish two regimes, which we call ``near'' and ``far'', distinguished by which term dominates on the right side of Eq.~\eqref{eq:k_current_super_sub_thermal}. This is determined by the magnitude of $\Kfr$ relative to the ``mid-range'' threshold value
\begin{equation}
 \Kfr^\mathrm{mid} = \frac{9\pi T}{\mu_B^{(+)}} \simeq 
  \frac{T}{40\,\MeV}\,\frac{1200\,\MeV} {\mu_B^{(+)}}\ .
\label{eq:k_threshold}
\end{equation}
In the ``far regime'', $\Kfr \ll \Kfr^\mathrm{mid}$. This is guaranteed to occur at large $x$ where $\Kfr\to 0$. Then the term linear in $\Kfr$ dominates, so $\Kfr$ decays exponentially as $x\to\infty$, with
characteristic distance scale
\begin{align}
    L_{\rm far} &= \dfrac{\mu_B^{(+)}}{9\pi T}\sqrt{\dfrac{D_{\mathrm{K}}}{\ga_{\mathrm{K}}}} \notag\\
    &= (430\,\nm)\,
    \biggl(\dfrac{1200\,\MeV}{\mu_B^{(+)}}\biggr)^{\!7/6}
     \biggl(\dfrac{10\,\MeV}{T}\biggr)^{\!11/6}
     \biggl(\dfrac{0.4}{\al_s}\biggr)^{\!5/6}
    \,, \label{eq:thickness-far}
\end{align}
where we evaluated $D_{\mathrm{K}}$ using the first term in \eqref{eq:diffusion_coefficient} and $\gamma_{\mathrm{K}}$ from Eq.~\eqref{eq:cubic_rate}.

In the ``near'' regime, $\Kfr \gg\Kfr^\mathrm{mid}$. If $\Kfr(0^+)$ is well above $\Kfr^\mathrm{mid}$ then there will be a region of quark matter
close to the phase boundary that is in this regime.
Then Eq.~\eqref{eq:k_current_super_sub_thermal} reduces to
\begin{equation}
    \dfrac{d^2 \Kfr}{dx^2} =
    \dfrac{\ga_{\mathrm{K}}}{D_{\mathrm{K}}}\Kfr^3 \,,
    \label{eq:Kprofile-approx-near}
\end{equation}
so the K fraction decays algebraically rather than exponentially, $\Kfr(x){=}\Kfr(0^+)/(1+x/L_{\rm near})$, where 
\begin{align}
    L_{\rm near} &= \dfrac{1}{\Kfr(0^+)}\sqrt{\dfrac{2D_{\mathrm{K}}}{\ga_{\mathrm{K}}}} \notag\\
    &= (140\,\nm)\,
    \,\dfrac{1}{\Kfr(0^+)} \notag\\
    &\quad\times\biggl(\dfrac{1200\,\MeV}{\mu_B^{(+)}}\biggr)^{\!13/6}
     \biggl(\dfrac{10\,\MeV}{T}\biggr)^{\!5/6} \biggl(\dfrac{0.4}{\al_s}\biggr)^{\!5/6}
    \,,
    \label{eq:thickness-near}
\end{align}
where we have evaluated $D_{\mathrm{K}}$ using the first term in \eqref{eq:diffusion_coefficient} and $\gamma_{\mathrm{K}}$ from Eq.~\eqref{eq:cubic_rate}.
We conclude that the thickness of the conversion region is in the range of hundreds of nanometers. This holds if $\Kfr(0^+) < \Kfr^\mathrm{mid}$, in which case the entire conversion region is (approximately) ``far'', and also if  $\Kfr(0^+)>\Kfr^\mathrm{mid}$,
in which case at small $x$ there is a region in the ``near'' regime, extending out to where $\Kfr$ drops to $\Kfr^\mathrm{mid}$, after which
the rest of the conversion region is ``far''.
This supports our use of the planar approximation, since the typical curvature of a nuclear/quark boundary in neutron stars will be of order kilometers, much larger than the thickness of the boundary.

\subsection{Validity of the isothermal assumption}
\label{sec:isothermal-validity}

We now outline the criterion for the quark matter to remain isothermal as the phase boundary propagates.
Suppose the conversion region has some small spatially varying deviation from isothermality, of order $\De T$, with characteristic length scale $L$. In the rest frame of the fluid, the resultant temporal variation in temperature externally imposed on a fluid element as the phase boundary passes by is
\begin{equation}
 \dfrac{dT}{dt}\Bigr|_\mathrm{ext} =
 \dfrac{dT}{dx} u^{(+)} \sim \dfrac{\De T}{L}  u^{(+)} \, .
\end{equation}
Thermal conduction can relax the temperature variation at the rate 
\begin{equation}
    \dfrac{dT}{dt}\Bigr|_\mathrm{cond} =
    \dfrac{\ka_\mathrm{th}}{c_V}\dfrac{d^2T}{dx^2}
    \sim \dfrac{\ka_\mathrm{th}}{c_V} \dfrac{\De T}{L^2} 
\end{equation}
The fluid element will remain at the same temperature if conduction is faster than the externally imposed change, i.e., if
\[
u^{(+)} \ll \dfrac{\ka_\mathrm{th}}{c_V L} \, .
\]
From Ref.~\cite{Heiselberg:1993cr}, the thermal conductivity of quark matter is $\ka_\mathrm{th} = c_V \tau_\ka/3$ where
$\tau_\ka\simeq \pi^2/(4\zeta(3)\al_sT)$.
So the system remains isothermal if
\begin{equation}
\begin{array}{rl}
u^{(+)} \ll &\dfrac{\pi^2}{12\zeta(3)\,\al_s \,L\, T} \\[3ex]
\Rightarrow u^{(+)} \ll & 100\,\m\,\s^{-1}\,
\biggl(\dfrac{100\,\nm}{L}\biggr)
\biggl(\dfrac{10\,\MeV}{T}\biggr)
\biggl(\dfrac{0.4}{\al_s}\biggr)\ ,
\label{eq:isothermal-criterion}
\end{array}
\end{equation}
where we chose the typical distance scale of the
conversion region to be $100\,\nm$ based on our 
calculation in Sec.~\ref{sec:boundary-thickness} above. Depending on whether one is in the ``near'' or ``far'' regime of the boundary, the distance scale $L$ will have its own temperature dependence. Nevertheless, Eq.~\eqref{eq:isothermal-criterion} gives us a rough sense that boundaries moving at speeds of tens of meters per second or less can be reasonably assumed to be isothermal. As we will see, there are situations where the boundary moves faster than that; hence the importance of investigating the other limit, the adiabatic case, to which we now turn.

\section{Boundary propagation speed: adiabatic case}
\label{sec:speed-adiabatic}

\subsection{Adiabatic hydrodynamic equations}
\label{sec:adiabatic-equations}

The adiabatic limit is obtained by
setting thermal conductivity $\kappa_\mathrm{th}=0$ and radiative energy loss $Q_\nu=0$ in Eq.~\eqref{eq:front_system_thermal}.
Dropping terms of order $u^2$, we obtain the adiabatic steady-state  equations
\begin{subequations}\label{eq:front_system_adiabatic}
\begin{align}
\frac{d}{dx}(u n_B)&= 0\,,
\label{eq:baryon_conservation}\\
\frac{d}{dx}(h u) &=0\,,
\label{eq:energy_conservation}\\
 \frac{d}{dx}P&=0\,,
 \label{eq:momentum_conservation}\\
 \frac{d}{dx}J_{\mathrm{K}} &= -\Gamma_{\mathrm{K}}\ .
    \label{eq:K_conservation}
\end{align}
\end{subequations}
where $h=P+\eps$ is the enthalpy.
The first three equations impose constant baryon flux, enthalpy flux, and pressure.
These fluxes are fixed by choosing the baryon density, temperature, and speed of the incoming nuclear matter, $n_B(0^-)$, $T(0^-)$, and $u(0^-)$.  Eq.~\eqref{eq:K_conservation} leads to the same K transport equations as in the isothermal case \eqref{eq:reduced_BVP}, with the same boundary conditions  (Sec.~\ref{sec:isothermal_boundary_conditions}). As before, there is only one value of the boundary speed $u(0^-)$ that yields a well-behaved solution to the equations.
The difference is that in the evolution procedure described in Sec.~\ref{sec:isothermal-equations} we now determine $T(x)$ from the constant enthalpy flux. 

As in the isothermal case, we set the K density of freshly created quark matter $\azp$ to a value that gives an upper limit on the boundary speed.  In this case, we do this by setting the temperature of freshly created quark matter $T(0^+)$ to zero.
Intuitively this makes sense: larger values of $\azp$ correspond to quark matter with flavor content that is as similar as possible to neutron matter for which $\Kfr=1$. But as $\azp$ grows the quark matter has more unequal populations of the three flavors, making it less energetically favored. As $\azp$ becomes larger, the creation of the quark matter becomes more endothermic, until we reach the extreme case where the freshly created quark matter has zero temperature.

\begin{figure}[t]
  \centering
    \includegraphics[width=\columnwidth]{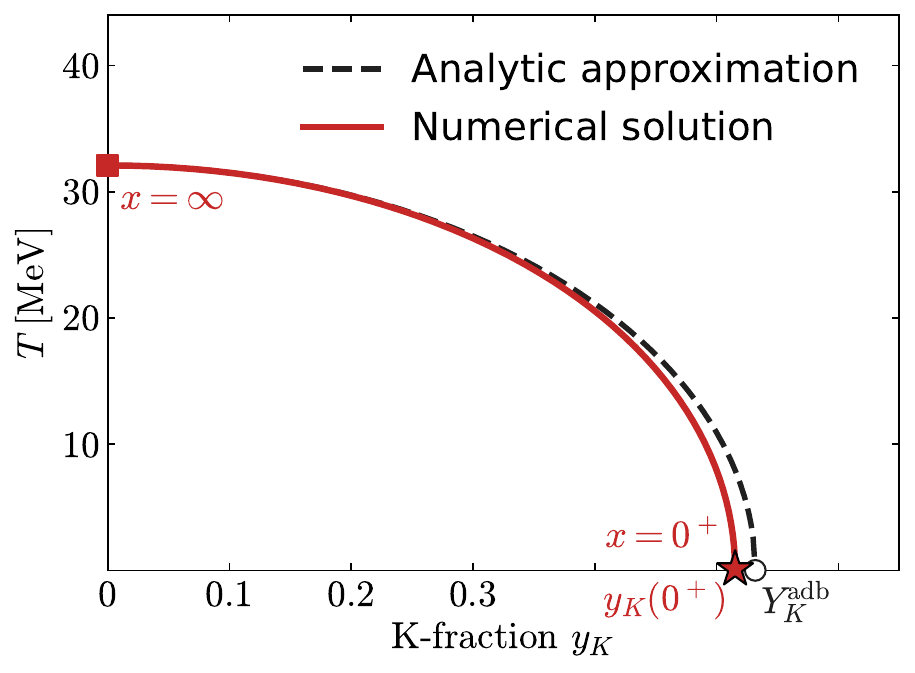}
  \caption{
  The trajectory (red line) in the $(\Kfr,T)$ plane that is followed by adiabatic quark matter in the conversion region, from $x=0^+$ to $x=\infty$. The dashed curve is the relevant quark-matter isobar from the analytic approximation Eq.~\eqref{eq:QM-EoS-2nd-order}. This example is for
   $T(0^-)=10~\MeV$, $n_B(0^-)=3.5n_0$.
   }
\label{fig:isobar_a_T}
\end{figure}

This picture is confirmed by our numerical calculations. The red line in Fig.~\ref{fig:isobar_a_T} shows the projection of a solution to the adiabatic steady-state equations onto the $(\Kfr,T)$ plane.
At $x=0^+$ the quark matter has some initial K fraction $\Kfr(0^+)$ which determines the initial temperature $T(0^+)$ (the red star in the figure).
As $x$ increases, the system moves upwards along the red line, ending at $\Kfr=0$ and some final temperature $T(\infty)$ when $x\to\infty$ (the red square in the figure).
We define $\Kfradb$ as the maximum possible value of $\Kfr(0^+)$, which is achieved if $T(0^+)=0$. 

In our numerical computations presented in Sec.~\ref{sec:results} we will set $T(0^+)$
to a small but finite value, for numerical tractability.

\subsection{Analytic approximation}
\label{sec:adiabatic-approx}

As in the isothermal case, we can obtain an approximate analytic expression for the propagation speed of the boundary by assuming that, as well as the conserved fluxes mentioned above, baryon density $n_B^{(+)}$,
baryon chemical potential $\mu_B^{(+)}$, and fluid speed $u^{(+)}$ are independent of $x$ in the quark matter region. Temperature and K fraction $\Kfr$ are allowed to vary with $x$. 
The calculation is described in Appendix~\ref{sec:adiabatic-analytic}, and yields the result (Eq.~\eqref{eq:adiabatic_approx_appendix}) 
\begin{align}
u^{\max}_\mathrm{adb} (0^-) = (180\,\m\s^{-1})\,
&\dfrac{n_B^{(+)}}{n_B(0^-)}
\biggl(\!\dfrac{\mu_B^{(+)}}{1200\,\MeV}\!\biggr)^{\!2}
\times \notag\\
\biggl(\dfrac{0.4}{\al_s}\biggr)^{\!5/6}
& \dfrac{ (\Kfradb)^{7/6}}{\sqrt{1-\Kfradb}} \, .\label{eq:adiabatic_speed_scaling}
\end{align}
where $\Kfradb$ is obtained by solving Eq.~\eqref{eq:adiabatic_matching}.

This approximation, which (see Fig.~\ref{fig:adiabatic-contour-compare}) agrees reasonably well with the numerical solution, 
indicates that, as in the isothermal case, the maximum boundary speed will typically be of order $100\,\m\s^{-1}$.

In this expression the only factor that could drive the speed to a significantly higher value is $1/\sqrt{1-\Kfradb}$.
To see when $\Kfradb$ could approach 1, we recall that $\Kfradb$ is the largest possible K fraction in the freshly created quark matter at $x=0^+$.
The K fraction in neutron matter is 1, so if $\Kfradb=1$ then the pressure at the boundary is so high that nuclear matter can deconfine to quark matter with the same flavor content, without requiring any
weak interactions. In our framework it is not surprising that as one approaches that regime, the boundary speed diverges.

\begin{figure}[t]
    \centering
    \includegraphics[width=1\linewidth]{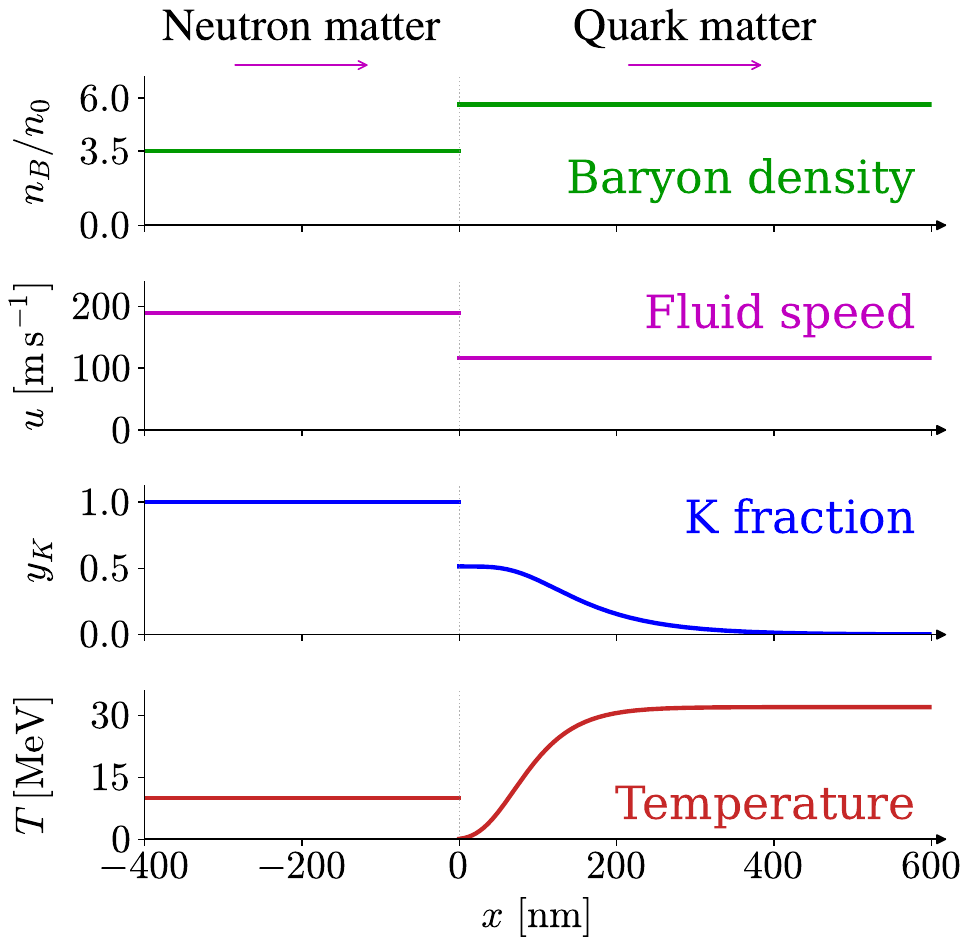}
    \caption{Example of a numerically calculated boundary profile in the adiabatic case, where metastable nuclear matter at density
    $n_B(0^-)=3.5n_0$ and temperature $T(0^-)=10\,\MeV$
    converts to quark matter at $T(0^+)=0.1\,\MeV$. 
    For these parameters (marked by the black star in Fig.~\ref{fig:speed-adiabatic}) the phase boundary moves at $u(0^-)=189\,\m\s^{-1}$.
   }
    \label{fig:boundary_profile}
\end{figure}

\begin{figure}[t]
    \includegraphics[width=\linewidth]{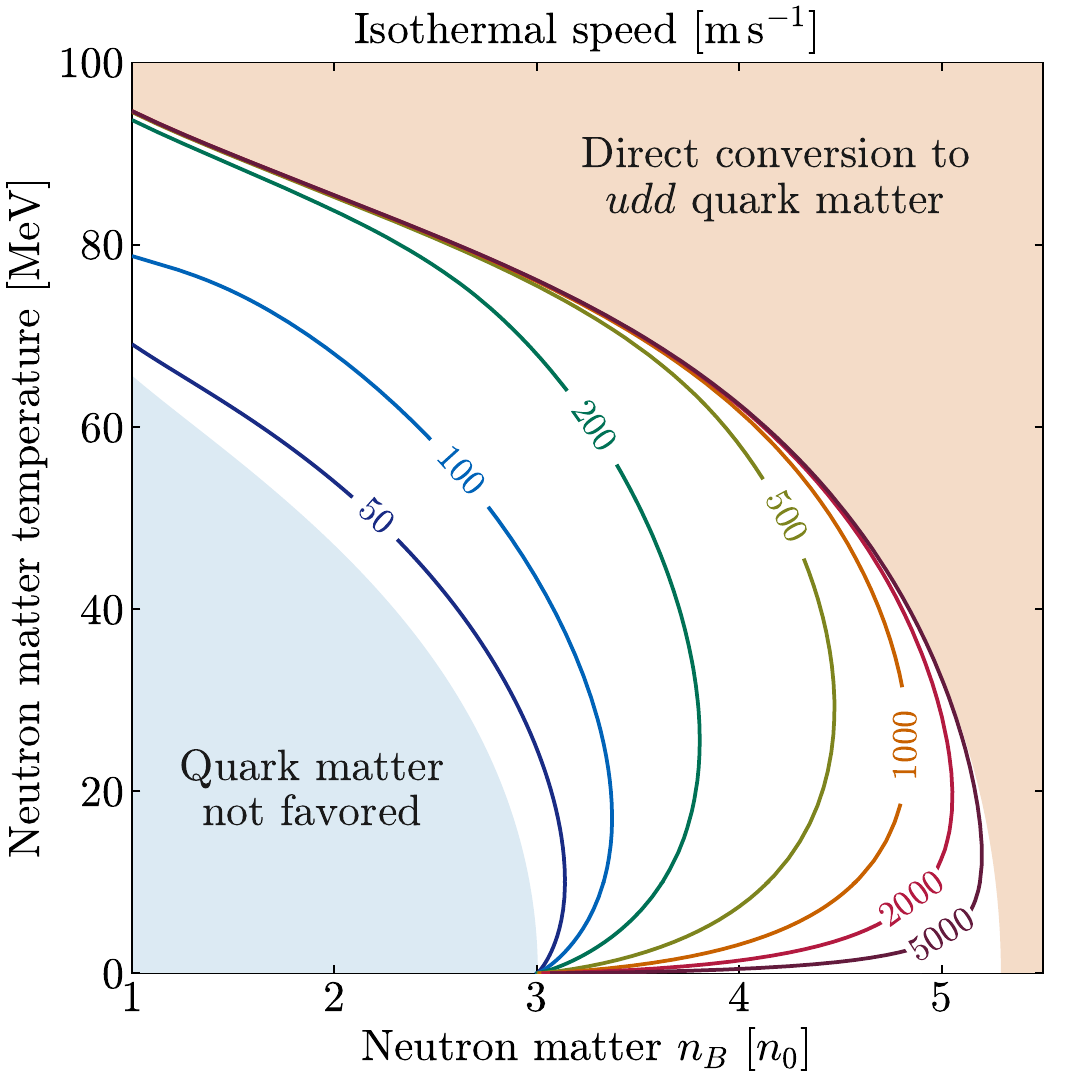}
    \caption{
    Contour plot of the numerically calculated maximum isothermal boundary propagation speed as a function of neutron matter density and ambient temperature. 
    }
    \label{fig:speed-isothermal}
\end{figure}

\section{Results}
\label{sec:results}

In this section we show results for the maximum phase boundary propagation speed obtained by numerically solving the steady-state equations for the boundary profile, in the isothermal (Sec.~\ref{sec:speed-isothermal}) and adiabatic  (Sec.~\ref{sec:speed-adiabatic}) limits.

For the quark matter EoS, the only free parameter is the bag constant, which we set to $U_\text{bag}^{1/4}=189.2\,\MeV$, which 
places the zero-temperature nuclear-quark phase transition at neutron matter density $n_B=3\,\nsat$.

\subsection{Typical boundary profile}
\label{sec:profile}

We first, in Fig.~\ref{fig:boundary_profile}, show an example of a boundary profile obtained by solving the steady-state K transport equations.
This example is for the adiabatic scenario. As boundary conditions 
we set the incoming neutron matter to have density $n_B(0^-)=3.5n_0$ and temperature $T(0^-)=10\,\MeV$, and freshly created quark matter has temperature $T(0^+)=0.1\,\MeV$. 
As noted in Sec.~\ref{sec:adiabatic-equations}, we obtain the maximum boundary speed by letting $T(0^+)$ tend to zero, which in our numerical calculations means setting it to such a small value that the result no longer depends on it: we found that $T(0^+)=0.1\,\MeV$ is a suitable value.
Solving the resultant eigenvalue problem, we obtain the speed of the incoming nuclear matter $u(0^-)=189\,\mathrm{m\,s^{-1}}$ and the boundary profile shown in Fig.~\ref{fig:boundary_profile}, with $\Kfr(0^+)\simeq 0.52$.

The figure shows that as we cross the boundary from nuclear matter to quark matter, the baryon density jumps to a higher value, as expected for such a transition, and the fluid speed drops, as required by baryon number conservation. The temperature drop is imposed to maximize the boundary speed as described above, and this determines the K fraction
at $x=0^+$, which is lower than in nuclear matter. This is also expected, since smaller $\Kfr$ means more strangeness, and our chosen $n_B(0^-)$ and $T(0^-)$ put the neutron matter in the pressure range where 3-flavor quark matter is thermodynamically favored over neutron matter, but 2-flavor ($udd$) quark matter is not, so there must be some strangeness in the freshly created quark matter. 

The spatial profile of the K fraction shows how
flavor is transported: the gradient in K fraction causes diffusion of K away from the boundary, i.e., diffusion of strangeness into the boundary from the conversion region $0^+<x\lesssim 500\,\nm$ where it is created by weak interactions. The flatness of the K fraction at the boundary reflects a divergence in the diffusion coefficient $D_{\mathrm{K}}$, which depends inversely on temperature (Appendix \ref{sec:K-diffusion}), so in the adiabatic case, where 
we set $T(0^+)$ to a small value so as to maximize the boundary speed, a small K gradient can supply the necessary strangeness to the boundary.  In the isothermal case, the diffusion coefficient is fixed by the temperature, so the K-fraction profile is convex. As $x\to\infty$, the K fraction approaches zero, meaning that the strangeness fraction increases until the quark matter reaches its chemically-equilibrated state.

\subsection{Isothermal results}
 
Fig.~\ref{fig:speed-isothermal} 
shows a contour plot of the maximum boundary propagation speed, calculated numerically 
following the procedure described in Sec.~\ref{sec:speed-isothermal}, as a function of the neutron matter density and the ambient temperature. 

The white region is the range of densities and temperatures where the phase boundary can propagate because neutron matter is metastable against conversion to quark matter with some strangeness. 

In the lower-left shaded region, the ambient pressure is below the transition pressure, so quark matter with any amount of strangeness is not favored over neutron matter. As one would expect, the propagation speed drops to zero as the system approaches this regime. 
The edge of this region is the phase transition line where neutron matter and chemically-equilibrated quark matter at the same pressure and temperature have the same Gibbs free energy per baryon. It is therefore determined by static properties of the equation of state. At $T=0$ this
occurs when the neutron matter has density $3 n_0$, which we established by our choice of bag constant.

In the shaded region at upper right, the pressure is so high that quark matter without strangeness, i.e., with the same flavor content as neutron matter, is thermodynamically favored. In that case, boundary propagation can proceed without weak interactions. This corresponds to $P>P_\text{2-flav}$ in Fig.~\ref{fig:pressure-mu}. The edge of the shaded region is the phase transition line where neutron matter and two-flavor ($udd$) quark matter at the same pressure and temperature have the same Gibbs free energy per baryon, so it too is determined by static properties of the equation of state. 
As one approaches that regime from the white region, the maximum K fraction that freshly created quark matter can have while still being thermodynamically favored over neutron matter approaches the K fraction of neutron matter itself, i.e.~$\Kfriso\to 1$. As the difference in flavor content becomes smaller, less flavor-changing via weak interactions is needed, so the boundary propagates faster. In our formalism, we see this in the numerical results and
as a divergence in the analytic approximation  Eq.~\eqref{eq:isothermal_speed_scaling} when $\Kfriso\to 1$. 

From Fig.~\ref{fig:speed-isothermal}
we conclude that under typical thermodynamic conditions of mergers and supernovae ($T\gtrsim 1\,\MeV$) an isothermal phase boundary between metastable nuclear matter and quark matter will propagate at speeds of order 100 to $1000\,\m\s^{-1}$. (Recall that in making approximations and parameter choices we favored those that led to faster speeds.)  

As discussed in Sec.~\ref{sec:isothermal-validity}, a sufficiently fast-moving boundary will likely not remain isothermal, so the adiabatic approximation (next section) may be a better guide in that regime.

\subsection{Adiabatic results}
\begin{figure}
  \centering
  \includegraphics[width=\linewidth]{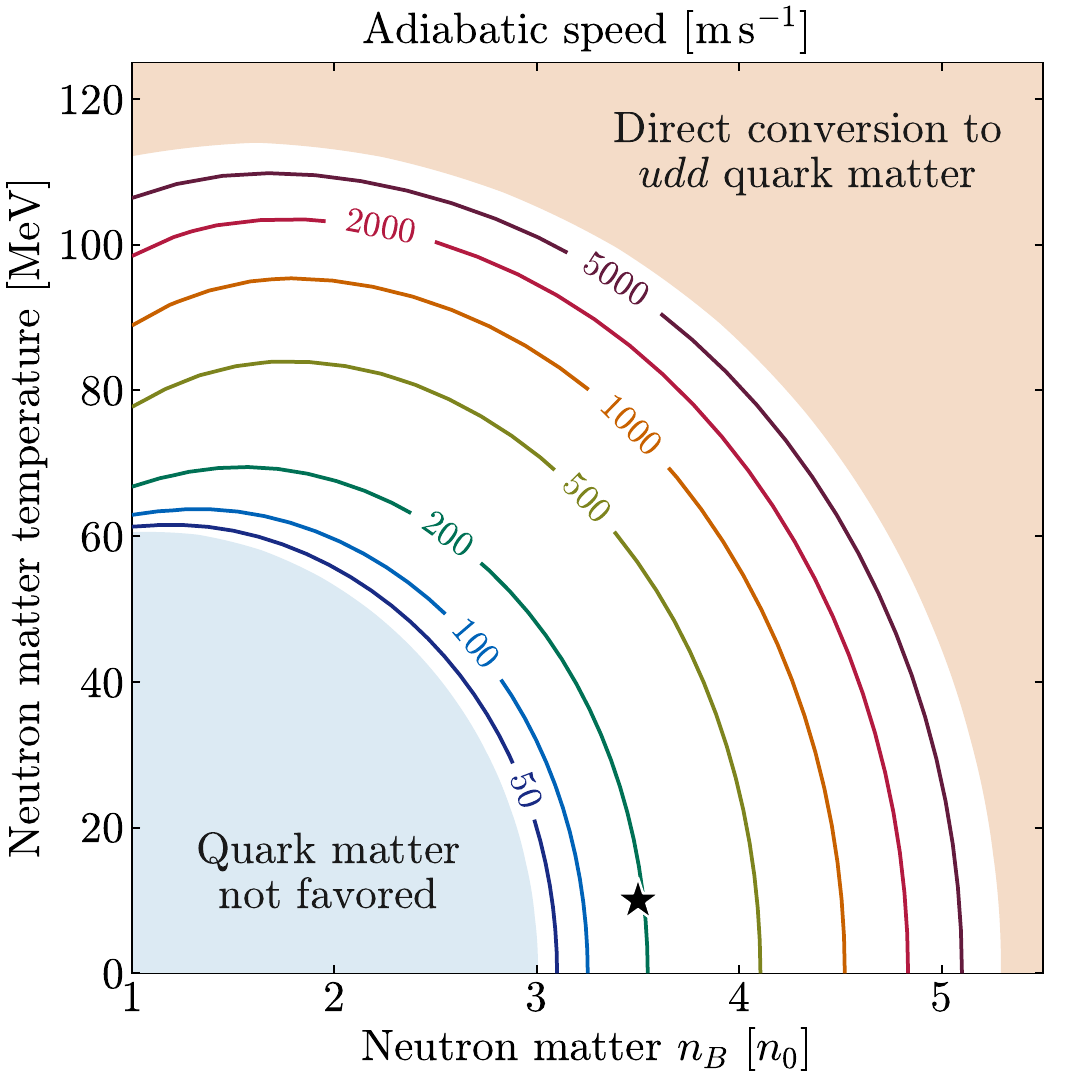}
  \caption{
  Full numerical phase-boundary speed $u(0^-)$ in $\m\,\s^{-1}$ as a function of the upstream baryon density and temperature, with $T(0^+)=0.1\,\MeV$ and $n_B^{\rm crit}(T{=}0)=3n_0\,.$
  The white band is the domain in which the moving-front solution exists.
  Below the lower boundary, neutron matter is stable against the assumed conversion, while the region with $\Kfradb\geq1$ lies outside the weak-interaction-limited branch described by our model.
  The contours are drawn at $50\,,$ $100\,,$ $200\,,$ $500\,,$ $1000\,,$ $2000\,,$ and $5000\,\m\,\s^{-1}\,.$
  The star marks the parameter values used for the example profile in Fig.~\ref{fig:boundary_profile}.}
  \label{fig:speed-adiabatic}
  \end{figure}

In Fig.~\ref{fig:speed-adiabatic} we show a contour plot of the numerically calculated maximum boundary propagation speed under adiabatic conditions, as a function of the neutron matter density $n_B(0^-)$ and temperature $T(0^-)$. As described above (Sec.~\ref{sec:profile}), for each value
of these parameters we maximize the
boundary propagation speed by setting $T(0^+)=0.1\,\MeV$.

As in Fig.~\ref{fig:speed-isothermal}, the white region is the range of densities and temperatures where the boundary propagates because neutron matter is metastable against conversion to quark matter with different flavor content.

In the shaded region at lower left, a transition to quark matter is not favored under adiabatic conditions.  At the edge of that region, a transition to chemically-equilibrated ($\mu_{\mathrm{K}}=\Kfr=0$) quark matter becomes thermodynamically possible.
In other words, for a given neutron matter temperature, the transition occurs at the neutron density where the neutron matter has the same pressure and enthalpy per baryon as quark matter with $\Kfr(0^+)=0$ and $T=0$. Locating the edge of such region corresponds to solving Eq.~\eqref{eq:adiabatic_matching} for $n_B(0^-)$ and $\mu_B^{(+)}$ at fixed $T(0^+)=0$ and $\mu_{\mathrm{K}}(0^+)=0$, for given $T(0^-)$.
As one would expect, the propagation speed drops to zero as the system approaches this regime. 

As in the isothermal case, the shaded region at upper right is where the pressure is so high that neutron matter is thermodynamically unstable against conversion to quark matter with the same flavor content, allowing boundary propagation to proceed without weak interactions. 

At the edge of that region, a transition to two-flavor ($\Kfr=1$) quark matter becomes possible.
For a given neutron matter temperature, the transition occurs at the neutron density where the neutron matter has the same pressure and enthalpy per baryon as quark matter with $\Kfr=1$ and $T=0$.
Locating the edge of such region corresponds to solving Eq.~\eqref{eq:adiabatic_matching} for $n_B(0^-)$ and $\mu_B^{(+)}$ at fixed $T(0^+)=0$ and $\Kfr(0^+)=1$ for given $T(0^-)$.
In our formalism, the propagation speed diverges as one approaches that regime because $\Kfradb\to 1$.

Unlike the isothermal regime, in the adiabatic case the boundary propagation speed at low temperature becomes independent of the temperature. 
This is because we maximized the phase boundary speed by setting the temperature of freshly created quark matter $T(0^+)$ to zero, so the temperature profile on the quark matter side, which plays a major role in setting the strangeness creation and diffusion rates, is not greatly influenced by $T(0^-)$.

We conclude from the results shown in Fig.~\ref{fig:speed-adiabatic} that under typical thermodynamic conditions of mergers and supernovae ($T\gtrsim 1\,\MeV$) an adiabatic phase boundary between metastable nuclear matter and quark matter will propagate at speeds of order 100 to $1000\,\m\s^{-1}$ at most. 

\subsection{Impact on interface modes in the inspiral}
\label{sec:interface-modes}
Our results are directly relevant to the search for signatures of a nuclear/quark interface in neutron stars, particularly in the context of a merger.
Interface modes are a potential source of signatures of the presence of a nuclear/quark interface. They arise from deformation of the interface in response to pressure variations. The behavior of an interface mode is determined by the ratio $u_\mathrm{iso}/v_\mathrm{osc}$, where $v_\mathrm{osc}=2\pi f\De r$
is the speed at which the oscillation is trying to move the boundary, and $u_\mathrm{iso}$ is the speed at which a small deformation of the phase boundary relaxes back to its equilibrium position.
We computed an upper limit on this speed in the isothermal limit in Eq.~\eqref{eq:speed-iso-LR}. We discuss the assumption of isothermality in Sec.~\ref{sec:isothermal-validity}. (Note that we have only computed the speed at which metastable nuclear matter can be converted to quark matter, not the speed of the opposite process.)

All recent analyses \cite{Tonetto:2020bie,Counsell:2025hcv,Pereira:2025xsi} assume $u_\mathrm{iso}\ll v_\mathrm{osc}$, i.e., that interconversion of the phases is too slow to affect the oscillation. However, if $u_\mathrm{iso} \gg v_\mathrm{osc}$, then the boundary can propagate fast enough to track the isobaric contour of the critical pressure; the restoring force and thus the mode itself will vanish (see discussion in the nuclear and hyperonic cases in Refs.~\cite{Zhao:2025pgx, Ghosh:2026ldg}).
If $u_\mathrm{iso}\sim v_\mathrm{osc}$, we expect phase lag effects such as phase conversion dissipation \cite{Alford:2014jha}, which can lead to an overdamping of modes.

From the upper limit Eq.~\eqref{eq:speed-iso-LR}, we obtain 
\begin{equation}
\begin{array}{rl}
\dfrac{u_\mathrm{iso}}{v_\mathrm{osc}} &\lesssim 1.7 
\Bigl(\dfrac{1\,\mu\m}{\De r} \Bigr)^{\!1/2} 
\Bigl(\dfrac{1\,\kHz}{f} \Bigr) 
\Bigl(\dfrac{ T}{1\,\MeV} \Bigr)^{\!1/6} c_s \, 
\, \Bigl(\dfrac{\nsat}{n_B^\mathrm{crit}} \Bigr)
\\[3ex]
& \Bigl(\dfrac{0.4}{\al_s}\Bigr)^{\! 5/6}
\Bigl(\dfrac{dn_B/dr}{1\,\nsat/\km}\Bigr)^{\! 1/2}
\Bigl(\dfrac{\mu_B}{1200\,\MeV}\Bigr)^{\!10/3}
\sqrt{\dfrac{1-\la_n}{\la_n}} \, ,
\label{eq:imode-criterion}
\end{array}
\end{equation}
where $dn_B/dr$ is the density gradient in the star near the phase boundary and $\la_n$ is the ratio of nuclear to quark density at the critical point (Eq.~\eqref{eq:lambda-def}).
The main feature is that as the amplitude $\De r$ decreases, the upper limit on ${u_\mathrm{iso}}/{v_\mathrm{osc}}$ increases. This is because the interface oscillation speed $v_\mathrm{osc}\propto\De r$ drops faster than the boundary
relaxation speed $u_\mathrm{iso}\propto \sqrt{\De r}$, so the ratio goes as $(\De r)^{-1/2}$.
Quantitatively, for displacements much greater than $1\,\mu\m$ we find 
${u_\mathrm{iso}} \ll {v_\mathrm{osc}}$ so the boundary relaxes slowly, allowing the oscillation to occur. When the amplitude drops to about $1\,\mu\m$, it is possible for the relaxation and the oscillation to have comparable timescales, so we expect maximum dissipation.
For $\De r \ll 1\,\mu\m$ the boundary could relax faster than
the oscillation, quenching the mode. 

Note that, as discussed in Sec.~\ref{sec:isothermal-validity}, if the displacement becomes large enough, the resultant
boundary propagation speed may rise beyond the level where our assumption of isothermality is valid. 

\section{Conclusion}
\label{sec:conclusion}

In this work, we have studied the propagation of the 
phase boundary between metastable nuclear matter and energetically preferred quark matter. This is relevant to the development of signatures of a first-order transition between
nuclear matter and quark matter in astrophysical contexts such as neutron star mergers or supernovae.
We focus on the speed at which such a boundary can propagate, since this plays a crucial role in determining how the first-order transition affects the dynamics.
We avoided the complications of neutrino transport/radiation by neglecting leptons and Urca processes, but we included the dominant flavor-equilibrating process in quark matter, and argued that including additional channels that require equilibration will only slow the boundary further.  We also avoided a direct treatment of heat transport by studying the two extreme cases of isothermal and adiabatic conditions.

Our main result, presented in Figs.~\ref{fig:speed-isothermal} and \ref{fig:speed-adiabatic}, with approximate analytic expressions in Secs.~\ref{sec:isothermal-approx} and \ref{sec:adiabatic-approx},
is that a nuclear/quark phase boundary will propagate at a speed that depends on the density and temperature of the nuclear matter, but is generally in the $10^2$ to $10^3\,\m\s^{-1}$ range. This is slow on the timescale of post-merger dynamics, which we can approximate with the inverse of the dominant postmerger peak frequency of \mbox{$f_\text{peak}\approx 2.5$ kHz}: \mbox{$\tau_\text{hydro}\approx 0.4$ ms}.  Simulations of first-order phase transitions \cite{Most:2018eaw,Bauswein:2018bma,Espino:2023llj,Weih:2019xvw,Harada:2023eyg,Bauswein:2020ggy,Haque:2022dsc,Fujimoto:2022xhv,Fujimoto:2024ymt} have generally assumed the phase boundary follows the critical pressure, moving at speeds of order kilometers per millisecond (see, e.g., Ref.~\cite{Weih:2019xvw}, Fig.~4). Our results suggest that in the post-merger phase the frozen composition approximation would be more accurate. Note, however, that the global evolution timescale of a long-lived remnant of $\mathcal{O}(100)$ ms is potentially comparable to the timescale set by phase boundary propagation across tens of meters. We therefore conclude that more realistic modeling of phase boundary propagation is needed.

For the inspiral phase, in contrast, current treatments of interface modes assume frozen composition, which is required for the mode to exist. Our results confirm that this is a reasonable assumption under isothermal conditions for modes that displace the interface by more than about $10^{-6}\,\m$. A more realistic analysis including leptonic contributions to thermal conduction would be needed to determine whether the frozen composition approximation remains valid at much higher amplitudes.

We found that at temperatures above about $10\,\MeV$ the isothermal and adiabatic propagation speeds were comparable. At lower temperatures there was a significant difference, but since the isothermal approximation becomes untenable for
fast-moving boundaries, it seems likely that
the adiabatic behavior, where the speed becomes independent of the
nuclear matter temperature, is a better guide.
A careful treatment of heat conduction and radiation would be needed to clarify the correct low-temperature behavior.

Our analysis makes a set of assumptions, outlined
in Sec.~\ref{sec:assumptions}, that simplify the calculations while retaining the essential physics, and are chosen so that any bias is in the direction of overestimating the boundary speed. There are many ways in which our work can be developed, as we now describe.

Including leptons would give a more realistic model of both nuclear matter (allowing a non-zero proton fraction) and quark matter. Such a model would have to
include an additional flavor equilibration channel, where isospin is equilibrated via Urca processes~\cite{Niebergal:2010ds,Ouyed:2017nuy,Furusawa:2015vfn}. A model that included electrons and neutrinos would be equipped to study the effects of heat transport, and of energy loss via neutrino radiation. At higher temperatures the effects of neutrino trapping might become relevant.
As a further enhancement of the model one could include hyperons in nuclear matter, and a mass for the strange quark.

Another natural extension of our work would be to study the effects of color superconductivity (CSC) in quark matter. CSC phases are believed to have critical temperatures in the range $10$-$100\,\MeV$~\cite{Alford:2007xm}, so they may well be present, and could complicate the dynamics considerably if temperature variation leads to the appearance and disappearance of the color superconducting condensate. Moreover, different CSC phases will have very different properties, to varying degrees suppressing flavor-changing rates by gapping the quark spectrum, altering diffusive transport, and in some cases introducing superfluidity.

For the analysis of oscillation modes, the next step is to calculate the propagation speed of the boundary in the reverse direction, with metastable quark matter converting to hadronic matter. This will be relevant whenever phase boundary movement is driven by pressure oscillations that include rarefaction as well as compression. One could then estimate the strength of ``phase conversion dissipation", a dissipative effect stemming from the phase lag between the actual phase boundary and the surface of critical pressure \cite{Alford:2014jha}.

Our hydrodynamic description is based on an ideal fluid description.
This could be improved by adding dissipative corrections such as shear viscosity and explicitly treating heat conduction and radiation.
Note that the effects of weak interaction-driven bulk viscosity are already included in our calculation, since they
arise from the phase lag between pressure and K number density, both of which we explicitly evolve.

We obtained upper bounds on the propagation speed by imposing physically motivated limits on the composition and temperature of the freshly created quark
matter (equal Gibbs free energy per baryon to that of neutron matter in the isothermal case and setting its temperature to zero
in the adiabatic case). We expect that even stronger limits could be obtained by requiring that
the entropy current not decrease across the interface, giving a lower maximum speed.

Future work could also go beyond the one-dimensional approximation to study boundaries whose curvature radius is small enough to be non-negligible compared to the boundary thickness. This would be relevant in the early stages of the growth of a recently nucleated bubble of quark matter. It is also  connected to the possibility of instabilities in the boundary shape that might enhance its growth \cite{Horvath:1988nb,
Link:1992dm,Adams:1992qt,Huet:1992ex,Drago:2005yj,Herzog:2011sn,
Drago:2015fpa,Furusawa:2015vfn}, although we anticipate that the need for weak interactions will
always limit its propagation speed.

A related aspect deserving further study is the full time evolution of the phase boundary. Going beyond the steady-state scenario by solving the time-dependent hydrodynamic/diffusive equations would, as well as revealing instabilities, clarify the validity of some of our other assumptions, such as neglecting any disturbance that might propagate ahead of the boundary into the nuclear matter phase. It could also clarify how the boundary would evolve if the surface tension were low enough to allow charge separation into spatially mixed phases.

\section*{Acknowledgements} 
We thank Nils Andersson, Luca Boccioli, Suprovo Ghosh, Joaquin Grefa, Sophia Han, Aviral Prakash, and Anna Suliga for valuable feedback and discussions.
MGA, JS, and LB are partly supported by the U.S. Department of Energy, Office of Science, Office of Nuclear Physics, under Award No.~\#DE-FG02-05ER41375. LB is additionally supported by the PCLB Foundation. AH acknowledges financial support by the UKRI under the Horizon Europe Guarantee project EP/Z000939/1.

\appendix
\section{Bag model of quark matter}
\label{sec:bag_model}
Although we neglect electromagnetic interactions and leptons, we will impose electrical neutrality since that ensures that at sufficiently large $\mu_{\mathrm{K}}$ quark matter can have the same flavor content as neutron matter. We therefore write $n_u=n_B$, $n_d=n_B(1+\Kfr)$, and $n_s=n_B(1-\Kfr)$.
The pressure is the sum of the quark  
and gluon contributions with a deconfined vacuum energy offset (bag constant)~\cite{Madsen:1998uh,Buballa:2003qv},
\begin{equation}
\begin{array}{rl}
 P_\text{QM}(n_B,\Kfr,T) &= P_q(n_B,T)
 + P_q\bigl(n_B(1+\Kfr),T\bigr)  \\[1ex]
  & +\ P_q\bigl(n_B(1-\Kfr),T\bigr)
  +P_g(T)-U_\text{bag} \ ,
\end{array}
 \label{eq:QM-bag-EoS}
\end{equation}
where $P_q(n_f,T)$ is the pressure of a free massless Fermi gas of three colors of a single quark flavor at net number density $n_f$, and $P_g(T)$ is the pressure of free gluons,
\begin{align}
 P_q(n_f,T)&=\frac{\mu_f^4}{4\pi^2}+\frac{\mu_f^2T^2}{2}+\frac{7\pi^2T^4}{60}\,,\label{eq:P_f}\\
 P_g(T)&=\dfrac{8\pi^2}{45}T^4\,,\\
 n_f&=\frac{\mu_f^3}{\pi^2}+\mu_fT^2\,.\label{eq:n_f}
\end{align}
These expressions are exact for free massless quarks of three colors at arbitrary $\mu_f/T$ (Ref.~\cite{Laine:2022thermalnotes}, Eq.~(7.42)).
The density relation fixes each $\mu_f$, with $\mu_B=\mu_u+\mu_d+\mu_s$ and $\mu_{\mathrm{K}}=\mu_d-\mu_s$.

In our analytic approximations, we will expand the equation of state to second order in $\mu_{\mathrm{K}}$ and $T$, 
\begin{equation}
 P_{\text{QM}} \approx \frac{\mu_B^4}{108\pi^2}
+ \frac{\mu_B^2 \mu_{\mathrm{K}}^2}{12\pi^2}
 +\frac{\mu_B^2 T^2}{6} -U_\text{bag} \,,
 \label{eq:QM-EoS-2nd-order}
\end{equation}
\begin{align}
 n_{\mathrm{K}} & =\dfrac{\partial P_\mathrm{QM}}{\partial\mu_{\mathrm{K}}}\biggr|_{\mu_B,T} \simeq \frac{\mu_B^2\mu_{\mathrm{K}}}{6\pi^2}\,,
\label{eq:nK-approx}
 \\[2ex]
 n_B &=\dfrac{\partial P_\mathrm{QM}}{\partial\mu_B}\biggr|_{\mu_{\mathrm{K}},T}\simeq \dfrac{\mu_B^3}{27\pi^2}
 +\dfrac{\mu_B\mu_{\mathrm{K}}^2}{6\pi^2}+\dfrac{\mu_B T^2}{3}
 \,.
 \label{eq:nB-approx}
\end{align}

We can also express the quark matter properties in terms of the K fraction $\Kfr\,.$
To leading order,
\begin{equation}
\Kfr\equiv\dfrac{n_{\mathrm{K}}}{n_B}\simeq\dfrac{9\mu_{\mathrm{K}}}{2\mu_B}\,.
\label{eq:a-muK}
\end{equation}
The second-order expansion of the quark matter EoS is a good approximation for $\Kfr\ll 1$ but becomes less accurate as $\Kfr$ approaches 1, where $\mu_{\mathrm{K}}/\mu_B$ can be of order 0.5.

In all our numerical calculations we will set $U_\mathrm{bag}^{1/4}=189.1566~\MeV$. With our chosen nuclear equation of state, this places
the $T=0$ phase transition at $n_B=3\,n_0$.

\section{Strangeness creation and diffusion}
\label{sec:K-creation}

\label{sec:K-diffusion}
In this appendix, we describe the processes that affect the strangeness profile in the conversion region: strangeness creation via the weak interaction and strangeness diffusion.

The rate at which the nonleptonic process relaxes the K density has been calculated by Madsen \cite{Madsen:1993xx}. Since we explore the temperature range $T\lesssim 100\,\MeV$ with $\mu_B/3 \gtrsim 300\,\MeV$, our numerical calculations use an expression based on the low-temperature expansion of the rate. 
To improve on the assumption in Eq.~(23) of Ref.~\cite{Madsen:1993xx} that $\mu_u=\mu_d$, 
we evaluate the prefactor with $\mu_u$ replaced by the average quark chemical potential $\mu_B/3$, giving the K destruction rate as
\begin{equation}
 \Gamma_{\mathrm{K}}(\mu_B,\mu_{\mathrm{K}},T)
 = \mathcal C_{\mathrm{K}} \Bigl(\dfrac{\mu_B}{3}\Bigr)^{\! 5} \mu_{\mathrm{K}}
 \left(\mu_{\mathrm{K}}^2+4\pi^2T^2\right)\,,
\label{eq:exact_rate}
\end{equation}
where
\begin{equation}
 \mathcal C_{\mathrm{K}}=
 \frac{16}{5\pi^5}G_F^2
 \sin^2\!\theta_C\cos^2\!\theta_C\,.
\label{eq:exact_prefactor}
\end{equation}
We have checked that this gives good agreement with the full calculation of the rate in Ref.~\cite{Madsen:1993xx}. We use the standard values for the Fermi constant \mbox{$G_F=1.16637\times10^{-11}\,\MeV^{-2}$} and Cabibbo angle \mbox{$\theta_C=13.02^\circ$}.

For the analytic approximations in Appendices~\ref{sec:isothermal-analytic} and \ref{sec:adiabatic-analytic}, we use the quadratic approximation to the equation of state (Appendix~\ref{sec:bag_model}) to express the rate in terms of the K fraction.
Using \eqref{eq:a-muK}, we obtain
\begin{equation}
\begin{array}{rl}
 \Gamma_{\mathrm{K}}(\Kfr,T) &\approx n_B\gamma_{\mathrm{K}}\left(\Kfr^3+\dfrac{81\pi^2T^2}{\mu_B^2}\Kfr\right)\,, \\[2ex]
 \gamma_{\mathrm{K}} &\equiv \dsp\frac{128}{3^8\times5\pi^3}
 G_F^2\sin^2\theta_C\cos^2\theta_C\,\mu_B^5\,.
\end{array} \label{eq:cubic_rate}
\end{equation}

The diffusion of the K flavor in quark matter is described by a diffusion coefficient $D_{\mathrm{K}}$, which, since the quarks are relativistic, is closely related to the mean free path.
This is determined by strong interactions, so we model it using
the single-gluon-exchange perturbative expression \cite{Heiselberg:1993cr}
\begin{equation}
 D_{\mathrm{K}}^{-1}
 =
 \frac{8N_f\alpha_s^2}{\pi}
 \left(
 h_D\frac{T^{5/3}}{q_D^{2/3}}
 +\frac{\pi^3T^2}{12q_D}
 \right)\,,
\label{eq:diffusion_coefficient}
\end{equation}
Here $N_f=3$ is the number of active quark flavors, $\alpha_s$ is the strong coupling, $h_D = \Gamma(\frac{8}{3})\zeta(\frac{5}{3})(2\pi)^{2/3}/6\simeq1.81$ is a numerical prefactor, $q_D$ is the Debye wavenumber defined by $q_D^2=g^2N_f\mu_B^2/(18\pi^2)\,,$ and $g^2=4\pi\alpha_s\,.$
In our numerical calculations we set $\al_s=0.4$ (Ref.~\cite{ParticleDataGroup:2026mpi}, Fig.~9.4).
In \eqref{eq:diffusion_coefficient} the first term comes from the interaction mediated by Landau-damped transverse gluons, and the second term comes from Debye-screened longitudinal gluons. 
The ratio of the Debye-screened to Landau-damped terms is $\sim 2 (T/\mu_B)^{1/3}$, so the first term is larger at temperatures up to $120\,\MeV$,
although because both terms have similar $T$ dependence they are already comparable (within a factor of 2) when the temperature rises above $15\,\MeV$.
In neutron star mergers the temperature can range from below $1\,\MeV$ (early inspiral) to about $70\,\MeV$, so for our numerical calculations we use the full expression, but for the analytic approximations of Appendices~\ref{sec:isothermal-analytic} and \ref{sec:adiabatic-analytic} we only use the Landau damping term.

\begin{figure}[t]
    \centering
    \includegraphics[width=0.48\textwidth]{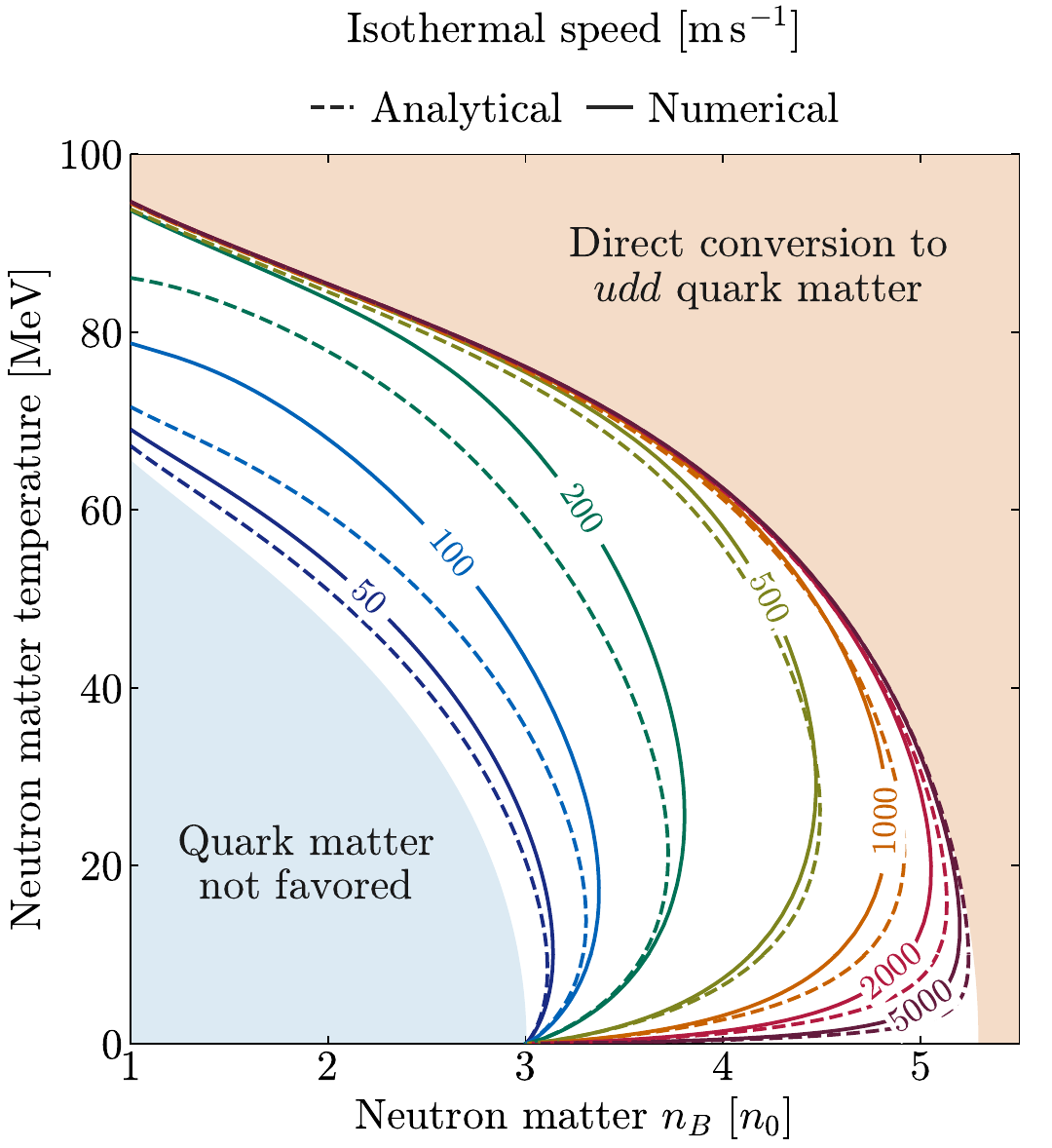}
    \caption{Comparison between numerically calculated isothermal phase boundary propagation speed (solid contours) and the analytic approximation Eq.~\eqref{eq:isothermal_speed_scaling}
    with $\Kfriso$ and $\mu_B^{(+)}$ from the full equation of state via Eq.~\eqref{eq:isothermal_matching} (dashed contours).}
    \label{fig:isothermal-contour-compare}
\end{figure}

\begin{figure}
    \centering
    \includegraphics[width=\linewidth]{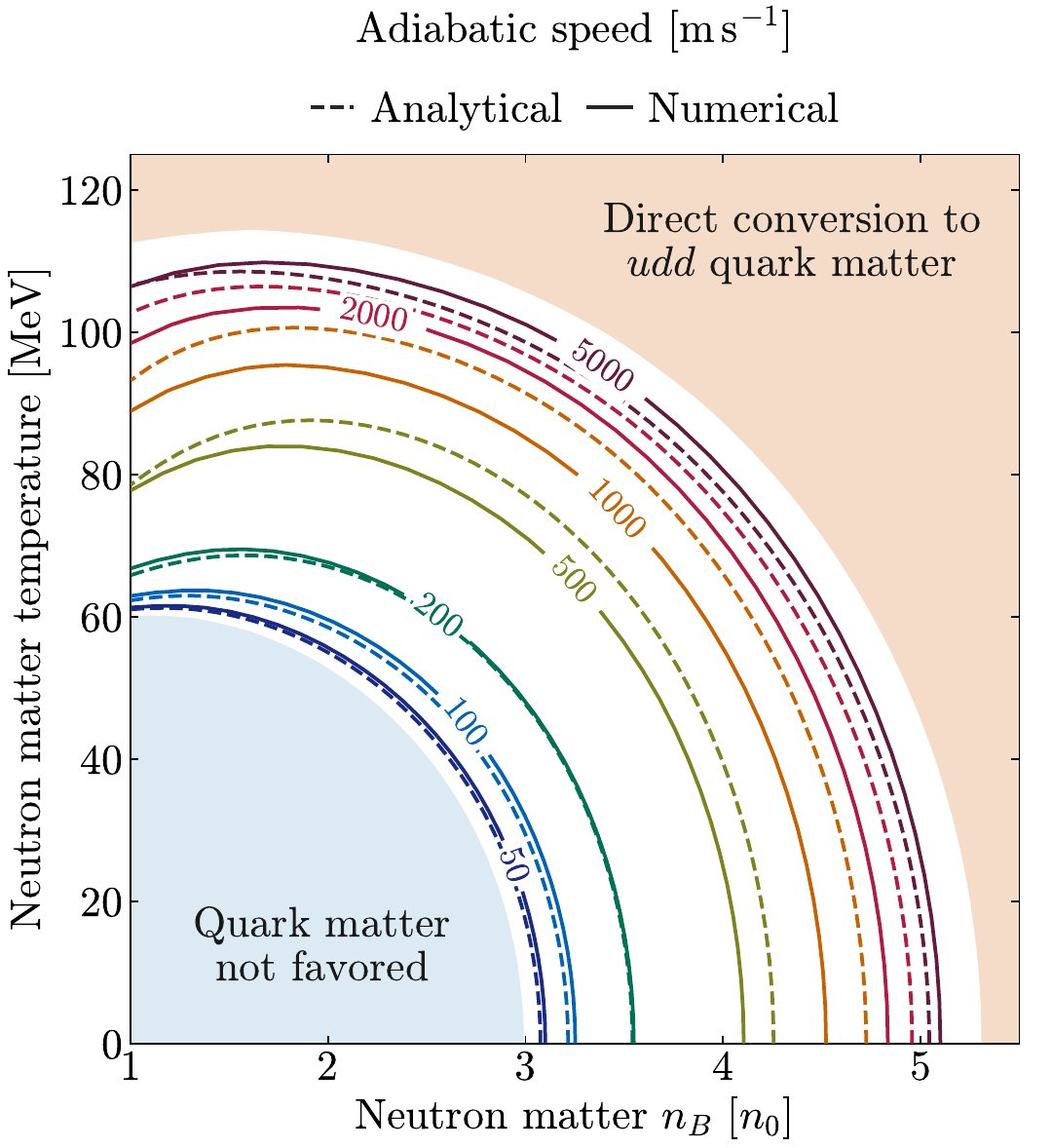}
    \caption{Comparison between numerically calculated adiabatic phase boundary propagation speed (solid contours) and the analytic approximation  Eq.~\eqref{eq:adiabatic_speed_scaling} (dashed contours).
    }
    \label{fig:adiabatic-contour-compare}
\end{figure}

\section{Analytic approximation: isothermal case}
\label{sec:isothermal-analytic}
To obtain an analytic approximate solution for the isothermal phase boundary propagation speed, we first note that the pressure of quark matter throughout the conversion region is constant, see Eq.~\eqref{eq:momentum_conservation_isothermal}. Since the pressure and temperature are constant, quark matter follows an isobar in the $(\mu_B,\mu_{\mathrm{K}})$ plane as shown in Fig.~\ref{fig:isobar_muB_muK}.

From the bag model equation of state \eqref{eq:QM-EoS-2nd-order}, we see that $d\mu_B/d\mu_{\mathrm{K}}|_P\sim -\mu_{\mathrm{K}}/\mu_B$, so along this isobar we expect $\mu_B$ (and consequently $n_B$, which is mainly determined by $\mu_B$) to vary only by a small amount, as seen in Fig.~\ref{fig:isobar_muB_muK}. We therefore
develop an analytic approach based on approximating $\mu_B$ and $n_B$ (and therefore the velocity $u$, see \eqref{eq:baryon_conservation_isothermal}) as constant
from $x=0^+$ to $\infty$, in addition to pressure and temperature, writing the $x$-independent baryon density in the quark matter as
\begin{equation}
n_B^{(+)} \equiv n_B(x) \quad \forall x>0 \,.
\label{eq:nBplus-def}
\end{equation}
We
define $\Bratio$ as the ratio of neutron matter to quark matter baryon density,
\begin{equation}
    \Bratio \equiv \dfrac{n_B(0^-)}{n_B^{(+)}} \,,
    \label{eq:lambda-def}
\end{equation}
which is always less than one. Imposing baryon conservation (Eq.~\eqref{eq:baryon_conservation_isothermal}),
the $x$-independent velocity of the quark matter is
\begin{equation}
u^{(+)} =\Bratio u(0^-)\,.
\label{eq:uplus-def}
\end{equation}
Since $n_B$ is independent of $x$, it is convenient to work in terms of the local K fraction $\Kfr(x)$ defined in Eq.~\eqref{eq:a_definition}.

To find the speed $u(0^-)$ we use Eq.~\eqref{eq:jump_K-} along with Eqs.~\eqref{eq:nBplus-def}, \eqref{eq:lambda-def}, \eqref{eq:uplus-def} to obtain
\begin{equation}
\begin{array}{rl}
u(0^-)  &= -\dfrac{D_{\mathrm{K}}(0^+)\Kfr'(0^+)}{\Bratio \bigl(1-\Kfr(0^+)\bigr)}  \,,\\[3ex]
\text{where}\quad \Kfr'(x) &\equiv \dfrac{d\Kfr}{dx} = \dfrac{1}{n_B^{(+)}} \dfrac{dn_{\mathrm{K}}}{dx} \,.
 \end{array}
\label{eq:interface_gradient}
\end{equation}
The boundary conditions determine $\Bratio$ and $\Kfr(0^+)$, but $D_{\mathrm{K}}(0^+)\Kfr'(0^+)$ is determined by the requirement that $\Kfr(\infty)=0$.
To impose this exactly, we would have to evolve $\Kfr(x)$ from $x=0^+$ to infinity using the K current equation Eq.~\eqref{eq:reduced_BVP}, which we cannot do analytically, but we can make a good estimate of the result. 
Multiplying Eq.~\eqref{eq:BVP_jK} by $D_{\mathrm{K}}(x)\Kfr'(x)$, using Eq.~\eqref{eq:BVP_nK} to eliminate $J_{\mathrm{K}}$, and integrating from $x=0^+$ to infinity, we find
\begin{equation}
 \dfrac{1}{2} \Bigl( D_{\mathrm{K}}(0^+)\,\Kfr'(0^+)\Bigr)^{\!2} = -u^{(+)}I_1 + I_2 \,,
 \label{eq:integrals}
\end{equation}
where $I_1$ and $I_2$ are positive dimensionless integrals over $x$ which can be rewritten as integrals over $\Kfr$, since $\Kfr(x)$ is expected to be a monotonically decreasing function over $0^+\leqslant x < \infty$ as the quark matter equilibrates in the conversion region behind the boundary.
\begin{equation}
\begin{array}{rl}
I_1 &= \dsp \int_{0^+}^\infty D_{\mathrm{K}}(x) \bigl(\Kfr'(x)\bigr)^2\,dx \,, \\[2ex]
  &= \dsp\int_0^{\Kfr(0^+)} -D_{\mathrm{K}} \Kfr'\,d\Kfr \,.
  \end{array}
  \label{eq:I1_definition}
\end{equation}
\begin{equation}
\begin{array}{rl}
I_2 &=-\dfrac{1}{n_B^{(+)}}\dsp\int_{0^+}^\infty  D_{\mathrm{K}} \Ga_{\mathrm{K}} \Kfr'\,dx \,, \\[2ex]
&= \dfrac{1}{n_B^{(+)}}\dsp\int_0^{\Kfr(0^+)} D_{\mathrm{K}} \Ga_{\mathrm{K}}\,d\Kfr \,.
 \end{array}
\label{eq:I2_definition}
\end{equation}
These expressions are valid no matter how strongly $D_{\mathrm{K}}$ and $\Ga_{\mathrm{K}}$ depend on $x$, so we will be able to use them in the adiabatic case also.

In an exact calculation, both integrands should be obtained from the solution to Eq.~\eqref{eq:reduced_BVP}, but we will now show how one can obtain reasonable approximations to both integrals without knowing the solution.

We first estimate $I_1$ because the estimate will turn out to depend on our desired result $u(0^-)$, requiring regrouping of Eq.~\ref{eq:interface_gradient}. 
We guess that typically the $I_1$ integrand $\phi(\Kfr)\equiv-D_{\mathrm{K}}(x)\Kfr'(x)$ will be a monotonically increasing function, rising from $\phi(0)=0$ to a maximum value $\phi(\Kfr(0^+))=\Bratio u(0^-)\bigl(1-\Kfr(0^+)\bigr)$ (from the boundary condition Eq.~\eqref{eq:interface_gradient}) which for brevity we will write as $\Phi$.

If $\phi$ rises linearly from $0$ to $\Phi$ over $0\leqslant \Kfr\leqslant \Kfr(0^+)$ then the area is a triangle, $I_1=\frac12 \Phi\Kfr(0^+)$.
If, as $\Kfr$ increases from 0, $\phi(\Kfr)$ jumps immediately to $\Phi$ and stays there, the area is the full rectangle, $I_1=\Phi\Kfr(0^+)$.
If $\phi$ instead stays near $0$ over almost the whole range and only rises to $\Phi$ at the very end, the area shrinks toward $0$. We therefore write $I_1$ in terms
of a ``sharpness factor'' $\xi$, where these extreme cases correspond to $\xi=1$ and $\xi=-1$,
\begin{equation}
\begin{aligned}
I_1&=\frac{1+\xi}{2}\,\Phi\Kfr(0^+)\\
&= \frac{1+\xi}{2} \Bratio u(0^-)\bigl(1-\Kfr(0^+)\bigr)\Kfr(0^+) \,.
\end{aligned}
\label{eq:xi-def}
\end{equation}
In some circumstances $\phi(\Kfr)$ may go outside the rectangle, but the parameterization in terms of $\xi$ is still valid.
In practice we find that the triangle approximation, $\xi=0$, gives good results in most cases.

Substituting this relation into \eqref{eq:integrals} and \eqref{eq:interface_gradient} yields
\begin{align}
 u^2(0^-)&= \frac{2 I_2}
 {\Bratio^2[1-\Kfr(0^+)][1+\xi \Kfr(0^+)]}\,.
\label{eq:speed_general}
\end{align}
We now evaluate $I_2$ in the isothermal regime.
The $K$ decay rate $\Ga_{\mathrm{K}}$ is given by Eq.~\eqref{eq:cubic_rate}, evaluated at the constant quark-side baryon chemical potential $\mu_B^{(+)}$.
At fixed $T$ and $\mu_B^{(+)}$, the coefficients $D_{\mathrm{K}}$ and $\gamma_{\mathrm{K}}$ are constant, and Eq.~\eqref{eq:I2_definition} reduces to
\begin{equation}
\begin{array}{rl}
 I_2 &= D_{\mathrm{K}}\gamma_{\mathrm{K}}\dsp\int_0^{\Kfr(0^+)}\left(\Kfr^3+\dfrac{81\pi^2T^2}{(\mu_B^{(+)})^2}\Kfr\right)d\Kfr \\[4ex]
 &= \dfrac{D_{\mathrm{K}}\gamma_{\mathrm{K}}\,\Kfr^2(0^+)}{4}\left(\Kfr^2(0^+)+\dfrac{162\pi^2T^2}{(\mu_B^{(+)})^2}\right)\,.
\end{array}
\label{eq:I2_isothermal}
\end{equation}
Substituting Eq.~\eqref{eq:I2_isothermal} into Eq.~\eqref{eq:speed_general}, we obtain the analytic estimate of the phase boundary speed,
\begin{equation}
 u_\mathrm{iso}^2(0^-)=\frac{D_{\mathrm{K}}\gamma_{\mathrm{K}}\,\Kfr^2(0^+)\bigl[\Kfr^2(0^+)+162\pi^2T^2/(\mu_B^{(+)})^2\bigr]}
 {2\Bratio^2\bigl(1-\Kfr(0^+)\bigr)\bigl(1+\xi \Kfr(0^+)\bigr)}\,.
\label{eq:speed_isothermal}
\end{equation}
The two terms inside the square brackets in the numerator arise from the cubic and linear contributions to the K decay rate in Eq.~\eqref{eq:cubic_rate}.
The cubic contribution dominates when $\Kfr(0^+)\gg 9\pi T/\mu_B^{(+)}$, while the thermal contribution dominates at higher temperatures or smaller $\Kfr(0^+)$.

As described in Sec.~\ref{sec:isothermal_boundary_conditions}, we set
$\Kfr(0^+)$, the K fraction in freshly created quark matter, to the value $\Kfriso$ that gives the maximum speed of the boundary $u^{\max}_\text{iso}(0^-)$.  As noted in Sec.~\ref{sec:isothermal_boundary_conditions}, we expect the speed to be a monotonically increasing function of $\Kfr(0^+)$ in the domain $0<\Kfr(0^+)<1$, and this is indeed seen as a property of Eq.~\eqref{eq:speed_isothermal} for any value of the sharpness factor $-1<\xi<1$. 
Approximating the diffusion coefficient Eq.~\eqref{eq:diffusion_coefficient} by its leading term gives
\begin{equation}
\begin{aligned}
u^{\max}_\mathrm{iso}(0^-)\simeq&(210\, {\rm m/s})
\frac{n_B^{(+)}}{n_B(0^-)}\\
&\times\left(\frac{\mu_B^{(+)}}{1200\,\MeV}\right)^{\! \frac{17}{6}}
\left(\frac{10\,\MeV}{T}\right)^{\! \frac{5}{6}}
\biggl(\dfrac{0.4}{\al_s}\biggr)^{\!5/6}\\
&\times
\frac{\Kfriso\sqrt{(\Kfriso)^2+162\pi^2T^2/(\mu_B^{(+)})^2}}
{\sqrt{1-\Kfriso}\sqrt{1+\xi \Kfriso}}\ .
\end{aligned}
\label{eq:isothermal_speed_appendix}
\end{equation}
In practice we will set $\xi=0$ (the triangle approximation described above).
Following the discussion in Sec.~\ref{sec:isothermal_boundary_conditions} we identify $\Kfriso$ as the value of $\Kfr(0^+)$ for which the 
Gibbs free energy per baryon at $x=0^-$ and $x=0^+$ is equal.

In Fig.~\ref{fig:isothermal-contour-compare}, we plot the isothermal phase boundary speed computed using the analytic expression Eq.~\eqref{eq:isothermal_speed_appendix} (dashed lines) and compare it with our numerical solutions of the equations in Sec.~\ref{sec:isothermal-equations} (solid lines).
The plot takes the neutron matter density $n_B(0^-)$ and temperature $T$ as input parameters, from which we have to obtain the baryon chemical potential in the quark matter $\mu_B^{(+)}$ which gives  $n_B^{(+)}$ via the quark matter equation of state. (Note that we use the full quark matter equation of state Eq.~\eqref{eq:QM-bag-EoS}, not its quadratic expansion.) From Eqs.~\eqref{eq:front_system_isothermal}, the pressure and temperature are constant across the phase boundary, and the condition for $\Kfr=\Kfriso$ is that the Gibbs free energy per baryon (average chemical potential) is also the same on both sides.
This gives us two conditions
\begin{equation}
\begin{aligned}
P_\mathrm{QM}\big(\mu_B^{(+)}, \mu_{\mathrm{K}}(0^+), T\big) &= P_\mathrm{NM}(n_B(0^-),T) \ , \\
g_\mathrm{QM}\big(\mu_B^{(+)}, \mu_{\mathrm{K}}(0^+), T\big) &= g_\mathrm{NM}(n_B(0^-),T) \ ,
\end{aligned}\label{eq:isothermal_matching}
\end{equation}
where (see Eq.~\eqref{eq:Gibbs-def}) because $\mu_{\mathrm{K}}=0$ in neutron matter the second equation can be rewritten
\begin{equation}
\mu_B^{(+)} + \Kfr(0^+)\mu_{\mathrm{K}}(0^+) = \mu_B(0^-) \, .
\end{equation}
We can then solve for the two unknowns $\mu_B^{(+)}$ and $\mu_{\mathrm{K}}(0^+)$, giving us all the information needed to evaluate Eq.~\eqref{eq:isothermal_speed_appendix} and obtain the isothermal phase boundary speed. 

\section{Analytic approximation: adiabatic case}
\label{sec:adiabatic-analytic}
As in the isothermal case, we approximate $\mu_B$, $n_B$, and $u$ as
independent of $x$ in the quark matter, but $T$ now varies with $x$.
We can then follow the same steps, leading to the 
integrals $I_1$ \eqref{eq:I1_definition} and $I_2$ \eqref{eq:I2_definition}.
As in the isothermal case, we parameterize $I_1$ in terms of a sharpness factor $\xi$ (Eq.~\eqref{eq:xi-def}) to obtain the same expression for the speed (Eq.~\eqref{eq:speed_general}) in terms of $I_2$. 

To evaluate $I_2$, we need to know how the K diffusion coefficient $D_{\mathrm{K}}$ and K creation rate $\Gamma_{\text{K}}$ vary through the conversion region, since they are functions of $T$, which is no longer constant.
In our approximation, the pressure and baryon chemical potential have constant values $P^{(+)}$ and $\mu_B^{(+)}$ in that region, so the system follows an isobar in the $\mu_{\mathrm{K}}$-$T$ plane.
Using our second-order expansion of the quark matter EoS (Eq.~\eqref{eq:QM-EoS-2nd-order}), the isobar takes the form of a quadrant of an ellipse in the $\mu_{\mathrm{K}}$-$T$ plane.
Since to this order there is a linear relationship between the K fraction $\Kfr$ and $\mu_{\mathrm{K}}$ (Eq.~\eqref{eq:a-muK}), the quark matter also follows an elliptical quadrant in the $\Kfr$-$T$ plane, 
\begin{equation}
 T^2=\frac{2(\mu_B^{(+)})^2}{81\pi^2}\bigl((\Kfradb)^2-\Kfr^2\bigr)\,
\label{eq:constant_pressure_path}
\end{equation}
as shown by the dashed line in Fig.~\ref{fig:isobar_a_T}.
We found Eq.~\eqref{eq:constant_pressure_path} by solving
\mbox{$P_{\text{QM}}(\mu_B^{(+)}, \Kfradb,T=0){=}P_{\text{QM}}(\mu_B^{(+)}, \Kfr,T)$}, where $\Kfradb$ is the value of $\Kfr$ at $T=0$ along the isobar (also see where the dashed line meets the $T=0$ axis in Fig.~\ref{fig:isobar_a_T}).
The value of $\Kfradb$ can be found to leading order in $\mu_{\mathrm{K}}/\mu_B$ and $T/\mu_B$ by solving \mbox{$P_{\text{QM}}(\mu_B^{(+)}, \Kfradb,T{=}0)=P^{(+)}$},
\begin{equation}
\Kfradb = \dfrac{3}{2}\dfrac{\sqrt{108\pi^2\bigl( P^{(+)}+ U_{\text{bag}} \bigr) - \bigl(\mu_B^{(+)}\bigr)^4}}{\bigl(\mu_B^{(+)}\bigr)^2} \,.
\label{eq:a-max}
\end{equation}

We can now evaluate the integral $I_2$ \eqref{eq:I2_definition} by using the results from
Appendix~\ref{sec:K-creation}
for $\Ga_{\mathrm{K}}(\Kfr,T)$ and $D_{\mathrm{K}}(\Kfr,T)$ (keeping only the first term), and using Eq.~\eqref{eq:constant_pressure_path} to express $T$ as a function of $\Kfr$. We find
\begin{align}
 I_2 = &\dfrac{27 \pi^{7/3}}{56\sqrt{2}}
 \dfrac{(\Kfradb)^{7/3}\ga_{\mathrm{K}}}{\al_s^{5/3} h_D \mu_B^{(+)}}\ \times\notag \\
 &\biggl[ 8 + \Bigl(1-\dfrac{\Kfr(0^+)^2}{(\Kfradb)^2}\Bigr)^{\!1/6}\,\Bigl(\dfrac{\Kfr(0^+)^2}{(\Kfradb)^2} - 8\Bigr) \biggr] \,.
\end{align}
Unlike the isothermal case, here $D_{\mathrm{K}}$ depends on $x$ via $T(x)$ and so cannot be factored out of the integral. This produces the $(\Kfradb)^{7/3}$ prefactor and the fractional powers.
So from \eqref{eq:speed_general},
\begin{align}
u_\mathrm{adb}^2&(0^-)
 =
 \frac{9\pi^{7/3}}
 {4\sqrt{2}\,h_D\alpha_s^{5/3}}\,
 \frac{\gamma_{\mathrm{K}} (\Kfradb)^{7/3}}
 {\mu_B^{(+)} \Bratio^2
 \bigl(1{-}\Kfr(0^+)\bigr)\bigl(1{+}\xi \Kfr(0^+)\bigr)}
\notag\\
 &\times
 \left[
 \frac{24}{7}
 -3\left(1-\frac{\Kfr^2(0^+)}{(\Kfradb)^2}\right)^{\! 1/6}
 \!\!\!-\frac{3}{7}
 \left(1-\frac{\Kfr^2(0^+)}{(\Kfradb)^2}\right)^{\! 7/6}
 \right]\,.
\label{eq:speed_modified}
\end{align}

Our framework does not predict the value of $\azp$, so as in the isothermal case, we will choose the value that gives the highest boundary propagation speed. 
Eq.~\eqref{eq:speed_modified} shows that the speed of the boundary grows as \azp\ gets larger.
The factor in square brackets has a weak dependence on $\azp$, while the denominator $\bigl(1-\Kfr(0^+)\bigr)\bigl(1+\xi \Kfr(0^+)\bigr)$ is a decreasing function of $\azp$ for every $-1\leqslant \xi\leqslant 1$, as in Appendix~\ref{sec:isothermal-analytic}.
To obtain the maximum boundary speed $u_\text{adb}^\text{max}(0^-)$ we therefore set
$\azp$ to the value given by Eq.~\eqref{eq:a-max}, which we see from Fig.~\ref{fig:isobar_a_T} is $\Kfradb$, since this corresponds to the lowest allowed initial quark matter temperature, $T(0^+)=0$.
  
Physically, it makes sense that larger \azp\ gives faster propagation of the boundary because it corresponds to a lower strangeness fraction in the freshly created quark matter, closer to the flavor content of the neutron matter, so it is easier to create.

Setting $\azp=\Kfradb$ in \eqref{eq:speed_modified} we find the maximum speed
\begin{align}
u^{\max}_\mathrm{adb} (0^-) = & (180\,\m\s^{-1})\,
\dfrac{n_B^{(+)}}{n_B(0^-)}
\biggl(\!\dfrac{\mu_B^{(+)}}{1200\,\MeV}\!\biggr)^{\!2}
 \notag\\
& \times
\biggl(\dfrac{0.4}{\al_s}\biggr)^{\!5/6}
\dfrac{ (\Kfradb)^{7/6}}{\sqrt{1-\Kfradb}\sqrt{1+\xi \Kfradb}} \, .\label{eq:adiabatic_approx_appendix}
\end{align}
As in the isothermal case, we find that setting $\xi=0$ yields a good approximation across the relevant range of densities and temperatures.

To obtain the results presented in Fig.~\ref{fig:adiabatic-contour-compare} we treat the
neutron matter state specified by $n_B(0^-)$ and $T(0^-)$ as input, from which we wish to obtain the quark matter
parameters $\mu_B^{(+)}$ and $\mu_{\mathrm{K}}(0^+)$.
To do this, we use the constancy across the phase boundary
of the pressure and the enthalpy per baryon (from Eq.~\eqref{eq:front_system_adiabatic}), giving two conditions
\begin{equation}
\begin{aligned}
  P_\mathrm{QM}\bigl(\mu_B^{(+)}\!,\mu_{\mathrm{K}}(0^+),T(0^+)\bigr)
  &= P_\mathrm{NM}\bigl(n_B(0^-),T(0^-)\bigr)\,,\\
  \frac{h_\mathrm{QM}\bigl(\mu_B^{(+)}\!,\mu_{\mathrm{K}}(0^+),T(0^+)\bigr)}{n_B^{(+)}}
  &= \frac{h_\mathrm{NM}\bigl(n_B(0^-),T(0^-)\bigr)}{n_B(0^-)}\,.
\end{aligned}
\label{eq:adiabatic_matching}
\end{equation}
Consistent with the derivation of Eq.~\eqref{eq:adiabatic_speed_scaling}, we evaluate $P_\mathrm{QM}$ and $h_\mathrm{QM}$ here with the second-order expansion Eq.~\eqref{eq:QM-EoS-2nd-order}.
Since we prescribe $T(0^+) = 0$ to maximize the speed, 
we can solve for the two unknowns $\mu_B^{(+)}$ and $\mu_{\mathrm{K}}(0^+)$.

\section{Small amplitude limit}
\label{sec:small-amplitude}

In this appendix we derive the isothermal boundary speed in the limit of a very small compression beyond the critical pressure, so that at the phase boundary the density of the neutron matter is above $n_B^{\text{crit}}(T)$ by a small amount $\Delta n_B$.
This is relevant to our discussion of the interface mode in Sec.~\ref{sec:interface-modes}.

As argued in our derivation of the isothermal analytic approximation in Appendix~\ref{sec:isothermal-analytic}, the baryon density and the velocity on the quark matter side are independent of the spatial coordinate $x$. 

We will now show that this approximation is justified when $\Kfr\ll 1$, e.g., for small-amplitude oscillations. Since the temperature and pressure are constant in space~\eqref{eq:front_system_isothermal}, we can write $n_B d\mu_B + n_\mathrm{K}d\mu_\mathrm{K} = 0$. Substituting $n_\mathrm{K}\simeq \chi_\mathrm{K}\mu_\mathrm{K}$, where from Eq.~\eqref{eq:QM-EoS-2nd-order} we can define the K susceptibility
\begin{equation}
    \chi_{\mathrm{K}}\equiv
    \left.\frac{\partial^2P}{\partial\mu_{\mathrm{K}}^2}
    \right|_{\mu_{\mathrm{K}}=0} \simeq\frac{(\mu_B^\mathrm{crit})^2}{6\pi^2}\,
\end{equation}
and integrate to obtain
\begin{equation}
\begin{aligned}
  \mu_B(x)&\simeq\mu_B(0^+)+\frac{n_B}{2\chi_{\mathrm{K}}}
  \bigl[(\Kfr(0^+))^2-\Kfr^2(x)\bigr]\\
  &\simeq\mu_B(0^+)\Bigl[1+\frac{(\Kfr(0^+))^2-\Kfr^2(x)}{9}\Bigr]\,,
\end{aligned}
  \label{eq:muB-variation}
\end{equation}
where we have also used Eq.~\eqref{eq:nB-approx} to leading order.
Equation~\eqref{eq:nB-approx} shows that $n_B$ varies by at most the same
relative amount, and therefore, by baryon number conservation
\eqref{eq:baryon_conservation_isothermal} so does $u=J_B/n_B$.
So to first order in $\Kfr(0^+)$ we can treat $\mu_B$, $n_B$, $u$, and
$D_{\mathrm{K}}$ as independent of $x$, with the values $\mu_B^{(+)}$,
$n_B^{(+)}$, and $u^{(+)}$ of Appendix~\ref{sec:isothermal-analytic}.

We also assume $\Kfr(0^+)\ll y_{\mathrm{K}}^{\mathrm{mid}}=9\pi T/\mu_B^{(+)}$,
i.e., \mbox{$\mu_{\mathrm{K}}\ll2\pi T$}. Since $\Kfr(x)\leqslant \Kfr(0^+)$, the whole
conversion region is then in the far regime of
Sec.~\ref{sec:boundary-thickness}, where the rate
Eq.~\eqref{eq:cubic_rate} is linear in $n_{\mathrm{K}}$. The assumption $\mu_{\mathrm{K}}\ll2\pi T$ allows us to approximate the rate of K destruction $\Ga_{\mathrm{K}}$ from Eq.~\eqref{eq:formal-eqs} as
\begin{equation}
    \Gamma_{\mathrm{K}} \approx w_{\mathrm{K}} n_{\mathrm{K}} \, ,
\end{equation}

where (see Eq.~\eqref{eq:cubic_rate})
\begin{equation}
w_{\mathrm{K}} \equiv \Bigl(\dfrac{9\pi T}{\mu_B^{(+)}}\Bigr)^2 \ga_{\mathrm{K}}
    =\frac{4\pi^2\mathcal{C}_{\mathrm{K}}}{\chi_{\mathrm{K}}}
    \left(\frac{\mu_B^{(+)}}{3}\right)^5 T^2\,.
    \label{eq:tauK_chiK}
\end{equation}

The K transport equations \eqref{eq:reduced_BVP}
then reduce to
\begin{equation}
    D_{\mathrm{K}}\Kfr''-u^{(+)}\Kfr'
    -\Kfr w_{\mathrm{K}}=0\,.
    \label{eq:linear_K_transport}
\end{equation}
This differential equation can be solved analytically. For a given interface value $\Kfr(0^+)$ and the boundary condition $\Kfr(\infty)=0$, we obtain \begin{equation}
    \Kfr(x)=\Kfr(0^+) e^{-kx}\,,
    \quad
    k=\frac{\sqrt{(u^{(+)})^2+4D_{\mathrm{K}} w_{\mathrm{K}}}
    -u^{(+)}}{2D_{\mathrm{K}}}\,.
    \label{eq:linear_K_solution}
\end{equation}
Using baryon number conservation, the boundary
condition \eqref{eq:jump_K-} becomes
\begin{equation}
    u^{(+)}(1-\Kfr(0^+))
    =-D_{\mathrm{K}}\Kfr'(0^+)=D_{\mathrm{K}} k\Kfr(0^+)\,.
\end{equation}
Combining this with Eq.~\eqref{eq:linear_K_solution}
yields
\begin{equation}
    u^{(+)}(2-\Kfr(0^+))
    =\Kfr(0^+)\sqrt{(u^{(+)})^2+4D_{\mathrm{K}} w_{\mathrm{K}}}\,.
\end{equation}
Squaring and rearranging gives
\begin{equation}
    (u^{(+)})^2(1-\Kfr(0^+))
    = D_{\mathrm{K}} w_{\mathrm{K}} \Kfr(0^+)^2\,.
\end{equation}
Using baryon number conservation across the
interface, $u^{(+)}=\Bratio u(0^-)$, we obtain 
\begin{equation}
    u^2(0^-)=\frac{1}{\Bratio^2} D_{\mathrm{K}} w_{\mathrm{K}}
    \frac{\Kfr(0^+)^2}{1-\Kfr(0^+)}\,.
    \label{eq:speed_linear_rate}
\end{equation}
This is the exact solution of the linearized
transport equation \eqref{eq:linear_K_transport}. This solution is equal to that of Eq.~\eqref{eq:speed_isothermal} when $\xi=0$ in the ``far'' region.
The maximum boundary speed is obtained by setting
$\Kfr(0^+)=\Kfriso$.

We now relate $\Kfriso$ to the compression
$\De n_B$ beyond the critical density
$\nBc$ of neutron matter.
Expanding the equations of state around the phase transition thermodynamic parameters at fixed temperature gives 
\begin{align}
    P_\mathrm{NM}
    &\simeq P_\mathrm{crit}+\nBc\De\mu_B+\frac{1}{2} \nBc/( c_s^2 \mu_B^\mathrm{crit})\,\De\mu_B^2\,,
    \label{eq:P_NM-expanded}
    \\
    P_\mathrm{QM}
    &\simeq P_\mathrm{crit}
    +n_B^\mathrm{crit,QM}\delta\mu_B
    +\frac{1}{2}\chi_{\mathrm{K}}\mu_{\mathrm{K}}^2\,,
    \label{eq:P_QM-expanded}
\end{align}

where
$\De\mu_B=\mu_B(0^-)-\mu_B^\mathrm{crit}$,
$\delta\mu_B=\mu_B(0^+)-\mu_B^\mathrm{crit}$,
and $n_B^\mathrm{crit,QM}=\nBc/\Bratio$, and where $c_s^2\equiv dP_\mathrm{NM}/d\ep|_T$ is the isothermal speed of sound in nuclear matter at the transition. To leading order in $\De\mu_B$, the matching
conditions \eqref{eq:isothermal_matching} then become
\begin{align}
    \nBc\De\mu_B
    &=n_B^\mathrm{crit,QM}\delta\mu_B
    +\frac{1}{2}\chi_{\mathrm{K}}\mu_{\mathrm{K}}^2\,,
    \\
    \De\mu_B
    &=\delta\mu_B+
    \frac{\chi_{\mathrm{K}}\mu_{\mathrm{K}}^2}{n_B^\mathrm{crit,QM}}\,.
\end{align}
Eliminating $\delta\mu_B$ yields
\begin{equation}
    \mu_{\mathrm{K}}^2(0^+)
    =\frac{2n_B^\mathrm{crit,QM}}{\chi_{\mathrm{K}}}
    (1-\Bratio)\De\mu_B\,,
\end{equation}
and therefore
\begin{equation}
    (\Kfriso)^2
    =\frac{2\chi_{\mathrm{K}}}{n_B^\mathrm{crit,QM}}
    (1-\Bratio)\De\mu_B\,.
    \label{eq:Yiso-small}
\end{equation}
Differentiating Eq.~\eqref{eq:P_NM-expanded}
with respect to $\mu_B$ at fixed temperature
and using $n_B=(\partial P_\mathrm{NM}/\partial\mu_B)_T$,
we obtain, to leading order in the compression,
\begin{equation}
    \De\mu_B\simeq
    \mu_B^\mathrm{crit}c_s^2
    \frac{\De n_B}{\nBc}\,.
    \label{eq:delta_mu_delta_nb}
\end{equation}

Inserting Eq.~\eqref{eq:tauK_chiK}, Eq.~\eqref{eq:Yiso-small}, and Eq.~\eqref{eq:delta_mu_delta_nb} into Eq.~\eqref{eq:speed_linear_rate} and using $\Kfriso\ll1$ gives 
\begin{align}
    u_\mathrm{iso}^2
    \simeq 27\frac{\De n_B}{\nBc}c_s^2
    \frac{1-\Bratio}{\Bratio}
    \frac{D_{\mathrm{K}}\gamma_{\mathrm{K}}\mu_B^\mathrm{crit}T^2}
    {\nBc}\,. \label{eq:speed-iso-LR}
\end{align}

The analytic solution \eqref{eq:linear_K_solution} also yields the characteristic
length scale of the conversion region,
\begin{align}
    L_\mathrm{conv}=k^{-1}
    &=\sqrt{\frac{D_{\mathrm{K}}}{w_{\mathrm{K}}\left(1-\Kfr(0^+)\right)}} \\ 
    &=L_\mathrm{far}\left[1+\frac{\Kfr(0^+)}{2}
    +\mathcal{O}(\Kfr(0^+)^2)\right]\,, \nonumber
\end{align}

where $L_\mathrm{far}=\sqrt{D_{\mathrm{K}}/w_{\mathrm{K}}}$ is the
characteristic length scale of the far regime
obtained in Sec.~\ref{sec:boundary-thickness},
Eq.~\eqref{eq:thickness-far}.
 
\section{Relation to Rankine--Hugoniot conditions}
\label{sec:rankine-hugoniot}

Our hydrodynamic flow equations Eqs.~\eqref{eq:front_system_thermal} reduce to
the relativistic Rankine--Hugoniot relations~\cite{Taub:1948zz} in the limit
where heat flow is ignored, $q_\mathrm{th}^x=0$.
Eqs.~\eqref{eq:baryon_conservation_thermal}--\eqref{eq:momentum_conservation_thermal}
then state that the baryon flux $j=n_Bu$, the momentum flux $P+hu^2$, and the
energy flux $h\gamma u$ are independent of $x$, so each takes the same value on
the two sides of the boundary. Here $h=P+\eps$ is the enthalpy density, $n_B$ is
the baryon density in the fluid rest frame, and $u=\gamma v$ is the $x$
component of the fluid four-velocity. Since $j$ is the same on both sides, it
is convenient to eliminate $u=j/n_B$ in favor of $j$, so that the momentum and
energy fluxes become $P+j^2h/n_B^2$ and $j\gamma h/n_B$, with
$\gamma^2=1+u^2=1+j^2/n_B^2$.

Equating the momentum flux on the two sides of the boundary gives the
Rayleigh line
\begin{equation}
P_\mathrm{QM}-P_\mathrm{NM}=j^2\left(\frac{h_\mathrm{NM}}{n_{B,{\rm NM}}^2}-\frac{h_\mathrm{QM}}{n_{B,{\rm QM}}^2}\right).
\label{eq:rayleigh_line}
\end{equation}
Since $j$ is the same on both sides, the energy flux implies that
$\gamma h/n_B$, and hence $(h/n_B)^2+j^2h^2/n_B^4$, is also the same on both
sides. Using Eq.~\eqref{eq:rayleigh_line} to eliminate $j^2$ here gives the Taub
adiabat
\begin{equation}
\begin{aligned}
&\left(\frac{h}{n_B}\right)_\mathrm{QM}^{2}-\left(\frac{h}{n_B}\right)_\mathrm{NM}^{2}\\
&\quad=\bigl(P_\mathrm{QM}-P_\mathrm{NM}\bigr)\left(\frac{h_\mathrm{NM}}{n_{B,{\rm NM}}^2}+\frac{h_\mathrm{QM}}{n_{B,{\rm QM}}^2}\right).
\end{aligned}
\label{eq:taub_adiabat}
\end{equation}
Factoring the left-hand side gives
\begin{equation*}
\begin{aligned}
&\left(\frac{h}{n_B}\right)_\mathrm{QM}-\left(\frac{h}{n_B}\right)_\mathrm{NM}
=\bigl(P_\mathrm{QM}-P_\mathrm{NM}\bigr)\\
&\quad\times
\frac{(h/n_B)_\mathrm{NM}\,n_{B,{\rm NM}}^{-1}+(h/n_B)_\mathrm{QM}\,n_{B,{\rm QM}}^{-1}}{(h/n_B)_\mathrm{NM}+(h/n_B)_\mathrm{QM}}\,,
\end{aligned}
\end{equation*}
where the last factor is the average of $1/n_B$ on the two sides, weighted by
the enthalpy per baryon. When the enthalpies per baryon on the two sides
differ by much less than their magnitude, as they do here, the weights are
equal to leading order in that difference. We then recover the classic
Rankine--Hugoniot relation
$h_2-h_1=\tfrac12(p_2-p_1)(1/\rho_1+1/\rho_2)$, where $\rho\propto n_B$ is the
mass density and $h_{1,2}$ are the specific enthalpies.

For $u\ll1$, the Rayleigh line forces equal pressures, up to corrections of
order $u^2$. The Taub adiabat then reduces to equal enthalpy per baryon, which
is Eq.~\eqref{eq:adiabatic_matching}.

\bibliographystyle{JHEP}
\bibliography{reflist}

@article{Ghosh:2026ldg,
    author = "Ghosh, Suprovo and Haber, Alexander and Andersson, Nils and Counsell, Andrew Rhys",
    title = "{Oscillations of Dissipative Neutron Stars: The Impact of Hyperonic Reaction Rates}",
    eprint = "2608.07311",
    archivePrefix = "arXiv",
    primaryClass = "gr-qc",
    month = "8",
    year = "2026"
}

@article{ParticleDataGroup:2026mpi,
    author = "Takahashi, F. and others",
    collaboration = "Particle Data Group",
    title = "{Review of Particle Physics}",
    doi = "10.1142/s0217751x26300115",
    journal = "Int. J. Mod. Phys. A",
    volume = "41",
    number = "22",
    pages = "2630011",
    year = "2026"
}

@article{Furusawa:2015gjj,
    author = "Furusawa, Shun and Sanada, Takahiro and Yamada, Shoichi",
    title = "{Hydrodynamical study on the conversion of hadronic matter to quark matter: I. Shock-induced conversion}",
    eprint = "1511.08148",
    archivePrefix = "arXiv",
    primaryClass = "nucl-th",
    doi = "10.1103/PhysRevD.93.043018",
    journal = "Phys. Rev. D",
    volume = "93",
    number = "4",
    pages = "043018",
    year = "2016"
}

@article{Niebergal:2010ds,
    author = "Niebergal, Brian and Ouyed, Rachid and Jaikumar, Prashanth",
    title = "{Numerical Simulation of the Hydrodynamical Combustion to Strange Quark Matter}",
    eprint = "1008.4806",
    archivePrefix = "arXiv",
    primaryClass = "nucl-th",
    doi = "10.1103/PhysRevC.82.062801",
    journal = "Phys. Rev. C",
    volume = "82",
    pages = "062801",
    year = "2010"
}

@article{Furusawa:2015vfn,
    author = "Furusawa, Shun and Sanada, Takahiro and Yamada, Shoichi",
    title = "{Hydrodynamical study on the conversion of hadronic matter to quark matter. II. Diffusion-induced conversion}",
    eprint = "1511.08153",
    archivePrefix = "arXiv",
    primaryClass = "nucl-th",
    doi = "10.1103/PhysRevD.93.043019",
    journal = "Phys. Rev. D",
    volume = "93",
    number = "4",
    pages = "043019",
    year = "2016"
}

@article{Espino:2023llj,
    author = "Espino, Pedro Luis and Prakash, Aviral and Radice, David and Logoteta, Domenico",
    title = "{Revealing phase transition in dense matter with gravitational wave spectroscopy of binary neutron star mergers}",
    eprint = "2301.03619",
    archivePrefix = "arXiv",
    primaryClass = "astro-ph.HE",
    doi = "10.1103/PhysRevD.109.123009",
    journal = "Phys. Rev. D",
    volume = "109",
    number = "12",
    pages = "123009",
    year = "2024"
}

@article{Bauswein:2018bma,
    author = "Bauswein, Andreas and Bastian, Niels-Uwe F. and Blaschke, David B. and Chatziioannou, Katerina and Clark, James A. and Fischer, Tobias and Oertel, Micaela",
    title = "{Identifying a first-order phase transition in neutron star mergers through gravitational waves}",
    eprint = "1809.01116",
    archivePrefix = "arXiv",
    primaryClass = "astro-ph.HE",
    doi = "10.1103/PhysRevLett.122.061102",
    journal = "Phys. Rev. Lett.",
    volume = "122",
    number = "6",
    pages = "061102",
    year = "2019"
}

@article{Chodos:1974je,
  author         = {Chodos, A. and Jaffe, R. L. and Johnson, K. and Thorn, C. B. and Weisskopf, V. F.},
  title          = {A New Extended Model of Hadrons},
  journal        = {Phys. Rev. D},
  volume         = {9},
  pages          = {3471--3495},
  year           = {1974},
  doi            = {10.1103/PhysRevD.9.3471}
}

@article{Farhi:1984qu,
  author         = {Farhi, Edward and Jaffe, R. L.},
  title          = {Strange Matter},
  journal        = {Phys. Rev. D},
  volume         = {30},
  pages          = {2379--2390},
  year           = {1984},
  doi            = {10.1103/PhysRevD.30.2379}
}

@article{Madsen:1998uh,
    author = "Madsen, Jes",
    editor = "Cleymans, J. and Geyer, H. B. and Scholtz, F. G.",
    title = "{Physics and astrophysics of strange quark matter}",
    eprint = "astro-ph/9809032",
    archivePrefix = "arXiv",
    doi = "10.1007/BFb0107314",
    journal = "Lect. Notes Phys.",
    volume = "516",
    pages = "162--203",
    year = "1999"
}

@article{Buballa:2003qv,
    author = "Buballa, Michael",
    title = "{NJL model analysis of quark matter at large density}",
    eprint = "hep-ph/0402234",
    archivePrefix = "arXiv",
    doi = "10.1016/j.physrep.2004.11.004",
    journal = "Phys. Rept.",
    volume = "407",
    pages = "205--376",
    year = "2005"
}

@article{Most:2018eaw,
    author = {Most, Elias R. and Papenfort, L. Jens and Dexheimer, Veronica and Hanauske, Matthias and Schramm, Stefan and St{\"o}cker, Horst and Rezzolla, Luciano},
    title = "{Signatures of quark-hadron phase transitions in general-relativistic neutron-star mergers}",
    eprint = "1807.03684",
    archivePrefix = "arXiv",
    primaryClass = "astro-ph.HE",
    doi = "10.1103/PhysRevLett.122.061101",
    journal = "Phys. Rev. Lett.",
    volume = "122",
    number = "6",
    pages = "061101",
    year = "2019"
}

@misc{qmc_rmf3,
    author = "Alford, Mark G. and Brodie, Liam and Haber, Alexander and Tews, Ingo",
    title = "{ABHT(QMC-RMF3) Equation of State}",
    howpublished = "\url{https://compose.obspm.fr/eos/299}",
    note = "CompOSE database"
}

@article{Alford:2022bpp,
    author = "Alford, Mark G. and Brodie, Liam and Haber, Alexander and Tews, Ingo",
    title = "{Relativistic mean-field theories for neutron-star physics based on chiral effective field theory}",
    eprint = "2205.10283",
    archivePrefix = "arXiv",
    primaryClass = "nucl-th",
    reportNumber = "LA-UR-22-23972",
    doi = "10.1103/PhysRevC.106.055804",
    journal = "Phys. Rev. C",
    volume = "106",
    number = "5",
    pages = "055804",
    year = "2022"
}

@article{Alford:2023rgp,
    author = "Alford, Mark G. and Brodie, Liam and Haber, Alexander and Tews, Ingo",
    title = "{Tabulated equations of state from models informed by chiral effective field theory}",
    eprint = "2304.07836",
    archivePrefix = "arXiv",
    primaryClass = "nucl-th",
    reportNumber = "LA-UR-23-23837",
    doi = "10.1088/1402-4896/ad03c8",
    journal = "Phys. Scripta",
    volume = "98",
    number = "12",
    pages = "125302",
    year = "2023"
}

@article{Alford:2017rxf,
    author = "Alford, Mark G. and Bovard, Luke and Hanauske, Matthias and Rezzolla, Luciano and Schwenzer, Kai",
    title = "{Viscous Dissipation and Heat Conduction in Binary Neutron-Star Mergers}",
    eprint = "1707.09475",
    archivePrefix = "arXiv",
    primaryClass = "gr-qc",
    doi = "10.1103/PhysRevLett.120.041101",
    journal = "Phys. Rev. Lett.",
    volume = "120",
    number = "4",
    pages = "041101",
    year = "2018"
}

@article{Weih:2019xvw,
    author = "Weih, Lukas R. and Hanauske, Matthias and Rezzolla, Luciano",
    title = "{Postmerger Gravitational-Wave Signatures of Phase Transitions in Binary Mergers}",
    eprint = "1912.09340",
    archivePrefix = "arXiv",
    primaryClass = "gr-qc",
    doi = "10.1103/PhysRevLett.124.171103",
    journal = "Phys. Rev. Lett.",
    volume = "124",
    number = "17",
    pages = "171103",
    year = "2020"
}

@article{Alford:2014jha,
    author = "Alford, Mark G. and Han, Sophia and Schwenzer, Kai",
    title = "{Phase conversion dissipation in multicomponent compact stars}",
    eprint = "1404.5279",
    archivePrefix = "arXiv",
    primaryClass = "astro-ph.SR",
    doi = "10.1103/PhysRevC.91.055804",
    journal = "Phys. Rev. C",
    volume = "91",
    number = "5",
    pages = "055804",
    year = "2015"
}

@article{Olinto:1986je,
    author = "Olinto, Angela V.",
    title = "{On the Conversion of Neutron Stars Into Strange Stars}",
    reportNumber = "MIT-CTP-1424",
    doi = "10.1016/0370-2693(87)91144-0",
    journal = "Phys. Lett. B",
    volume = "192",
    pages = "71",
    year = "1987"
}

@article{Madsen:1993xx,
    author = "Madsen, J.",
    title = "{Rate of the weak reaction s + u to u + d in quark matter}",
    doi = "10.1103/PhysRevD.47.325",
    journal = "Phys. Rev. D",
    volume = "47",
    pages = "325--330",
    year = "1993"
}

@article{Harada:2023eyg,
    author = "Harada, Reiko and Cannon, Kipp and Hotokezaka, Kenta and Kyutoku, Koutarou",
    title = "{Testability of the quark-hadron transition using gravitational waves from merging binary neutron stars}",
    eprint = "2310.13603",
    archivePrefix = "arXiv",
    primaryClass = "astro-ph.HE",
    reportNumber = "RESCEU-23/23",
    doi = "10.1103/PhysRevD.110.123005",
    journal = "Phys. Rev. D",
    volume = "110",
    number = "12",
    pages = "123005",
    year = "2024"
}

@article{Bauswein:2020ggy,
    author = "Bauswein, Andreas and Blacker, Sebastian",
    title = "{Impact of quark deconfinement in neutron star mergers and hybrid star mergers}",
    eprint = "2006.16183",
    archivePrefix = "arXiv",
    primaryClass = "astro-ph.HE",
    doi = "10.1140/epjst/e2020-000138-7",
    journal = "Eur. Phys. J. ST",
    volume = "229",
    number = "22-23",
    pages = "3595--3604",
    year = "2020"
}

@article{Haque:2022dsc,
    author = "Haque, Shamim and Mallick, Ritam and Thakur, Shashikesh Kumar",
    title = "{Effects of onset of phase transition on binary neutron star mergers}",
    eprint = "2207.14485",
    archivePrefix = "arXiv",
    primaryClass = "astro-ph.HE",
    doi = "10.1093/mnras/stad3839",
    journal = "Mon. Not. Roy. Astron. Soc.",
    volume = "527",
    number = "4",
    pages = "11575--11586",
    year = "2023"
}

@article{Fujimoto:2022xhv,
    author = "Fujimoto, Yuki and Fukushima, Kenji and Hotokezaka, Kenta and Kyutoku, Koutarou",
    title = "{Gravitational Wave Signal for Quark Matter with Realistic Phase Transition}",
    eprint = "2205.03882",
    archivePrefix = "arXiv",
    primaryClass = "astro-ph.HE",
    reportNumber = "INT-PUB-22-015",
    doi = "10.1103/PhysRevLett.130.091404",
    journal = "Phys. Rev. Lett.",
    volume = "130",
    number = "9",
    pages = "091404",
    year = "2023"
}

@article{Christian:2023hez,
    author = {Christian, Jan-Erik and Schaffner-Bielich, J{\"u}rgen and Rosswog, Stephan},
    title = "{Which first order phase transitions to quark matter are possible in neutron stars?}",
    eprint = "2312.10148",
    archivePrefix = "arXiv",
    primaryClass = "nucl-th",
    doi = "10.1103/PhysRevD.109.063035",
    journal = "Phys. Rev. D",
    volume = "109",
    number = "6",
    pages = "063035",
    year = "2024"
}

@article{Fujimoto:2024ymt,
    author = "Fujimoto, Yuki and Fukushima, Kenji and Hotokezaka, Kenta and Kyutoku, Koutarou",
    title = "{Signature of hadron-quark crossover in binary-neutron-star mergers}",
    eprint = "2408.10298",
    archivePrefix = "arXiv",
    primaryClass = "astro-ph.HE",
    reportNumber = "INT-PUB-24-041",
    doi = "10.1103/PhysRevD.111.063054",
    journal = "Phys. Rev. D",
    volume = "111",
    number = "6",
    pages = "063054",
    year = "2025"
}

@article{Alford:2006gy,
    author = "Alford, Mark G. and Schmitt, Andreas",
    title = "{Bulk viscosity in 2SC quark matter}",
    eprint = "nucl-th/0608019",
    archivePrefix = "arXiv",
    doi = "10.1088/0954-3899/34/1/005",
    journal = "J. Phys. G",
    volume = "34",
    pages = "67--102",
    year = "2007"
}

@article{Alford:2025tbp,
    author = "Alford, Mark and Harutyunyan, Arus and Sedrakian, Armen and Tsiopelas, Stefanos",
    title = "{Bulk viscosity of two-flavor color superconducting quark matter in neutron star mergers}",
    eprint = "2506.08144",
    archivePrefix = "arXiv",
    primaryClass = "nucl-th",
    doi = "10.3389/fspas.2025.1648066",
    journal = "Front. Astron. Space Sci.",
    volume = "12",
    pages = "1648066",
    year = "2025"
}

@article{Sad:2007afd,
    author = "Sa'd, Basil A. and Shovkovy, Igor A. and Rischke, Dirk H.",
    title = "{Bulk viscosity of strange quark matter: Urca versus non-leptonic processes}",
    eprint = "astro-ph/0703016",
    archivePrefix = "arXiv",
    doi = "10.1103/PhysRevD.75.125004",
    journal = "Phys. Rev. D",
    volume = "75",
    pages = "125004",
    year = "2007"
}

@article{Horvath:1988nb,
    author = "Horvath, J. E. and Benvenuto, O. G.",
    title = "{On the Stability of Slow Neutron Combustion in Astrophysical Objects}",
    doi = "10.1016/0370-2693(88)91302-0",
    journal = "Phys. Lett. B",
    volume = "213",
    pages = "516--520",
    year = "1988"
}

@article{Heiselberg:1991px,
    author = "Heiselberg, H. and Baym, G. and Pethick, C. J.",
    title = "{Burning of strange quark matter and transport properties of QCD plasmas}",
    doi = "10.1016/0920-5632(91)90313-4",
    journal = "Nucl. Phys. B Proc. Suppl.",
    volume = "24",
    pages = "144--147",
    year = "1991"
}

@article{Eckart:1940te,
    author = "Eckart, Carl",
    title = "{The Thermodynamics of irreversible processes. 3.. Relativistic theory of the simple fluid}",
    doi = "10.1103/PhysRev.58.919",
    journal = "Phys. Rev.",
    volume = "58",
    pages = "919--924",
    year = "1940"
}

@article{Lopez-Monsalvo:2010oeo,
    author = "Lopez-Monsalvo, C. S. and Andersson, N.",
    title = "{Thermal Dynamics in General Relativity}",
    eprint = "1006.2978",
    archivePrefix = "arXiv",
    primaryClass = "gr-qc",
    doi = "10.1098/rspa.2010.0308",
    journal = "Proc. Roy. Soc. Lond. A",
    volume = "467",
    pages = "738--759",
    year = "2010"
}

@article{Harutyunyan:2023nvt,
    author = "Harutyunyan, Arus and Sedrakian, Armen",
    title = "{Phenomenological Relativistic Second-Order Hydrodynamics for Multiflavor Fluids}",
    eprint = "2302.09596",
    archivePrefix = "arXiv",
    primaryClass = "nucl-th",
    doi = "10.3390/sym15020494",
    journal = "Symmetry",
    volume = "15",
    number = "2",
    pages = "494",
    year = "2023"
}

@article{Heiselberg:1993cr,
    author = "Heiselberg, H. and Pethick, C. J.",
    title = "{Transport and relaxation in degenerate quark plasmas}",
    doi = "10.1103/PhysRevD.48.2916",
    journal = "Phys. Rev. D",
    volume = "48",
    pages = "2916--2928",
    year = "1993"
}

@article{Lugones:1994xg,
    author = "Lugones, G. and Benvenuto, O. G. and Vucetich, H.",
    title = "{Combustion of nuclear matter into strange matter}",
    doi = "10.1103/PhysRevD.50.6100",
    journal = "Phys. Rev. D",
    volume = "50",
    pages = "6100--6109",
    year = "1994"
}

@article{Pagliara:2013tza,
    author = {Pagliara, Giuseppe and Herzog, Matthias and R{\"o}pke, Friedrich K.},
    title = "{Combustion of a neutron star into a strange quark star: The neutrino signal}",
    eprint = "1304.6884",
    archivePrefix = "arXiv",
    primaryClass = "astro-ph.HE",
    doi = "10.1103/PhysRevD.87.103007",
    journal = "Phys. Rev. D",
    volume = "87",
    number = "10",
    pages = "103007",
    year = "2013"
}

@article{Drago:2015fpa,
    author = "Drago, Alessandro and Pagliara, Giuseppe",
    title = "{Combustion of a hadronic star into a quark star: the turbulent and the diffusive regimes}",
    eprint = "1506.08337",
    archivePrefix = "arXiv",
    primaryClass = "nucl-th",
    doi = "10.1103/PhysRevC.92.045801",
    journal = "Phys. Rev. C",
    volume = "92",
    number = "4",
    pages = "045801",
    year = "2015"
}

@article{Counsell:2025hcv,
    author = "Counsell, A. R. and Gittins, F. and Andersson, N. and Tews, I.",
    title = "{Interface Modes in Inspiralling Neutron Stars: A Gravitational-Wave Probe of First-Order Phase Transitions}",
    eprint = "2504.06181",
    archivePrefix = "arXiv",
    primaryClass = "gr-qc",
    reportNumber = "LA-UR-25-22199, INT-PUB-25-008",
    doi = "10.1103/8hvq-6dy7",
    journal = "Phys. Rev. Lett.",
    volume = "135",
    number = "8",
    pages = "081402",
    year = "2025"
}

@article{Pereira:2025xsi,
    author = "Pereira, Jonas P. and Tonetto, Lucas and Bejger, Micha{\l} and Zdunik, J. Leszek and Haensel, Pawe{\l}",
    title = "{Dynamical Tides in Neutron Stars with First-Order Phase Transitions: The Role of the Discontinuity Mode}",
    eprint = "2504.16911",
    archivePrefix = "arXiv",
    primaryClass = "astro-ph.HE",
    doi = "10.1103/k7l9-hw8g",
    journal = "Phys. Rev. Lett.",
    volume = "135",
    number = "23",
    pages = "231401",
    year = "2025"
}

@article{Tonetto:2020bie,
    author = "Tonetto, L. and Lugones, G.",
    title = "{Discontinuity gravity modes in hybrid stars: assessing the role of rapid and slow phase conversions}",
    eprint = "2003.01259",
    archivePrefix = "arXiv",
    primaryClass = "astro-ph.HE",
    doi = "10.1103/PhysRevD.101.123029",
    journal = "Phys. Rev. D",
    volume = "101",
    number = "12",
    pages = "123029",
    year = "2020"
}

@article{Fischer:2021tvv,
    author = "Fischer, Tobias",
    title = "{QCD phase transition drives supernova explosion of a very massive star}",
    eprint = "2108.00196",
    archivePrefix = "arXiv",
    primaryClass = "astro-ph.HE",
    doi = "10.1140/epja/s10050-021-00571-z",
    journal = "Eur. Phys. J. A",
    volume = "57",
    number = "9",
    pages = "270",
    year = "2021"
}

@article{Fischer:2010wp,
    author = "Fischer, T. and Sagert, I. and Pagliara, G. and Hempel, M. and Schaffner-Bielich, J. and Rauscher, T. and Thielemann, F.-K. and Kappeli, R. and Martinez-Pinedo, G. and Liebendorfer, M.",
    title = "{Core-Collapse Supernova Explosions Triggered by a Quark-Hadron Phase Transition During the Early Post-Bounce Phase}",
    eprint = "1011.3409",
    archivePrefix = "arXiv",
    primaryClass = "astro-ph.HE",
    doi = "10.1088/0067-0049/194/2/39",
    journal = "Astrophys. J. Suppl.",
    volume = "194",
    number = "2",
    pages = "39",
    year = "2011"
}

@article{Fischer:2017lag,
    author = "Fischer, Tobias and Bastian, Niels-Uwe F. and Wu, Meng-Ru and Baklanov, Petr and Sorokina, Elena and Blinnikov, Sergei and Typel, Stefan and Kl{\"a}hn, Thomas and Blaschke, David B.",
    title = "{Quark deconfinement as a supernova explosion engine for massive blue-supergiant stars}",
    eprint = "1712.08788",
    archivePrefix = "arXiv",
    primaryClass = "astro-ph.HE",
    doi = "10.1038/s41550-018-0583-0",
    journal = "Nature Astron.",
    volume = "2",
    number = "12",
    pages = "980--986",
    year = "2018"
}

@article{Herzog:2011sn,
    author = "Herzog, Matthias and R{\"o}pke, Friedrich K.",
    title = "{Three-dimensional hydrodynamic simulations of the combustion of a neutron star into a quark star}",
    eprint = "1109.0539",
    archivePrefix = "arXiv",
    primaryClass = "astro-ph.HE",
    doi = "10.1103/PhysRevD.84.083002",
    journal = "Phys. Rev. D",
    volume = "84",
    pages = "083002",
    year = "2011"
}

@article{Ouyed:2022toz,
    author = "Ouyed, Rachid",
    title = "{The Macro-Physics of the Quark-Nova: Astrophysical Implications}",
    doi = "10.3390/universe8060322",
    journal = "Universe",
    volume = "8",
    number = "6",
    pages = "322",
    year = "2022"
}

@article{Leahy:2007we,
    author = "Leahy, Denis and Ouyed, Rachid",
    title = "{Supernova SN2006gy as a first ever Quark Nova?}",
    eprint = "0708.1787",
    archivePrefix = "arXiv",
    primaryClass = "astro-ph",
    doi = "10.1111/j.1365-2966.2008.13312.x",
    journal = "Mon. Not. Roy. Astron. Soc.",
    volume = "387",
    pages = "1193",
    year = "2008"
}

@article{Bhattacharyya:2006vy,
    author = "Bhattacharyya, Abhijit and Ghosh, Sanjay K. and Joardar, Partha S. and Mallick, Ritam and Raha, Sibaji",
    title = "{The conversion of Neutron star to Strange star: A two step process}",
    eprint = "astro-ph/0606523",
    archivePrefix = "arXiv",
    primaryClass = "astro-ph",
    doi = "10.1103/PhysRevC.74.065804",
    journal = "Phys. Rev. C",
    volume = "74",
    pages = "065804",
    year = "2006"
}

@article{Bombaci:2000cv,
    author = "Bombaci, Ignazio and Datta, Bhaskar",
    title = "{Conversion of neutron stars to strange stars as the central engine of gamma-ray bursts}",
    eprint = "astro-ph/0001478",
    archivePrefix = "arXiv",
    primaryClass = "astro-ph",
    doi = "10.1086/312497",
    journal = "Astrophys. J. Lett.",
    volume = "530",
    pages = "L69",
    year = "2000"
}

@article{Rosero-Gil:2020caj,
    author = "Rosero-Gil, J. A. and Lugones, G.",
    title = "{Electroweak decay of quark matter within dense astrophysical combustion flames}",
    eprint = "2010.04861",
    archivePrefix = "arXiv",
    primaryClass = "nucl-th",
    doi = "10.1103/PhysRevC.103.055816",
    journal = "Phys. Rev. C",
    volume = "103",
    number = "5",
    pages = "055816",
    year = "2021"
}

@article{Laine:2022thermalnotes,
    author = "Laine, Mikko and Vuorinen, Aleksi",
    title = "{Basics of thermal field theory -- a tutorial on perturbative computations}",
    eprint = "1701.01554v2",
    archivePrefix = "arXiv",
    primaryClass = "hep-ph",
    year = "2022"
}

@article{Zdunik:2006uw,
    author = "Zdunik, J. L. and Bejger, Michael and Haensel, P. and Gourgoulhon, E.",
    title = "{Energy release associated with a first-order phase transition in a rotating neutron star core}",
    eprint = "astro-ph/0610188",
    archivePrefix = "arXiv",
    doi = "10.1051/0004-6361:20066515",
    journal = "Astron. Astrophys.",
    volume = "465",
    pages = "533--539",
    year = "2007"
}

@article{Glendenning:1997fy,
    author = "Glendenning, Norman K. and Pei, S. and Weber, F.",
    title = "{Signal of quark deconfinement in the timing structure of pulsar spindown}",
    eprint = "astro-ph/9705235",
    archivePrefix = "arXiv",
    reportNumber = "LBL-39746",
    doi = "10.1103/PhysRevLett.79.1603",
    journal = "Phys. Rev. Lett.",
    volume = "79",
    pages = "1603--1606",
    year = "1997"
}

@article{Prasad:2022dom,
    author = "Prasad, R. and Mallick, Ritam",
    title = "{Spin-down induced quark-hadron phase transition in cold isolated neutron stars}",
    eprint = "2207.03234",
    archivePrefix = "arXiv",
    primaryClass = "astro-ph.HE",
    doi = "10.1093/mnras/stac2324",
    journal = "Mon. Not. Roy. Astron. Soc.",
    volume = "516",
    number = "1",
    pages = "1127--1136",
    year = "2022"
}

@article{Zhao:2025pgx,
    author = "Zhao, Tianqi and Rau, Peter B. and Haber, Alexander and Harris, Steven P. and Constantinou, Constantinos and Han, Sophia",
    title = "{Suppression of Composition g-modes in Chemically Equilibrating Warm Neutron Stars}",
    eprint = "2504.12230",
    archivePrefix = "arXiv",
    primaryClass = "astro-ph.HE",
    reportNumber = "N3AS-25-007, INT-PUB-25-011",
    doi = "10.3847/1538-4357/ae0198",
    journal = "Astrophys. J.",
    volume = "993",
    number = "2",
    pages = "161",
    year = "2025"
}

@article{Taub:1948zz,
    author = "Taub, A. H.",
    title = "{Relativistic Rankine-Hugoniot Equations}",
    doi = "10.1103/PhysRev.74.328",
    journal = "Phys. Rev.",
    volume = "74",
    pages = "328--334",
    year = "1948"
}

@article{Zhang:2026oke,
    author = "Zhang, Chen",
    title = "{Is Hadron-Quark Conversion Slow Enough to Stabilize Hybrid Stars?}",
    eprint = "2612.25286",
    archivePrefix = "arXiv",
    primaryClass = "hep-ph",
    month = "12",
    year = "2026"
}

@article{Ouyed:2017nuy,
    author = "Ouyed, Amir and Ouyed, Rachid and Jaikumar, Prashanth",
    title = "{Numerical Simulation of the Hydrodynamical Combustion to Strange Quark Matter in the Trapped Neutrino Regime}",
    eprint = "1706.05438",
    archivePrefix = "arXiv",
    primaryClass = "nucl-th",
    doi = "10.1016/j.physletb.2017.12.027",
    journal = "Phys. Lett. B",
    volume = "777",
    pages = "184--190",
    year = "2018"
}

@article{Alford:2007xm,
    author = {Alford, Mark G. and Schmitt, Andreas and Rajagopal, Krishna and Sch{\"a}fer, Thomas},
    title = "{Color superconductivity in dense quark matter}",
    eprint = "0709.4635",
    archivePrefix = "arXiv",
    primaryClass = "hep-ph",
    reportNumber = "MIT-CTP-3861",
    doi = "10.1103/RevModPhys.80.1455",
    journal = "Rev. Mod. Phys.",
    volume = "80",
    pages = "1455--1515",
    year = "2008"
}

@article{Link:1992dm,
    author = "Link, B.",
    title = "{Deflagration instability in the quark - hadron phase transition}",
    doi = "10.1103/PhysRevLett.68.2425",
    journal = "Phys. Rev. Lett.",
    volume = "68",
    pages = "2425--2428",
    year = "1992"
}

@article{Adams:1992qt,
    author = "Adams, Fred C. and Freese, Katherine and Langer, J. S.",
    title = "{Baryon number diffusion and instabilities in the quark / hadron phase transition}",
    eprint = "hep-ph/9209229",
    archivePrefix = "arXiv",
    reportNumber = "NSF-ITP-92-131, UM-AC-92-8",
    month = "8",
    year = "1992"
}

@article{Huet:1992ex,
    author = "Huet, Patrick Y. and Kajantie, Keijo and Leigh, Robert G. and Liu, Bao-Hua and McLerran, Larry D.",
    title = "{Hydrodynamic stability analysis of burning bubbles in electroweak theory and in QCD}",
    eprint = "hep-ph/9212224",
    archivePrefix = "arXiv",
    reportNumber = "SLAC-PUB-5943, SCIPP-92-56",
    doi = "10.1103/PhysRevD.48.2477",
    journal = "Phys. Rev. D",
    volume = "48",
    pages = "2477--2492",
    year = "1993"
}

@article{Drago:2005yj,
    author = "Drago, Alessandro and Lavagno, Andrea and Parenti, Irene",
    title = "{Burning of an hadronic star into a quark or a hybrid star}",
    eprint = "astro-ph/0512652",
    archivePrefix = "arXiv",
    doi = "10.1086/512112",
    journal = "Astrophys. J.",
    volume = "659",
    pages = "1519--1535",
    year = "2007"
}

\end{document}